# HPV vaccine hesitancy in Reddit discussions before, during, and after the COVID-19 pandemic: An analysis using large language models

**Short title:** HPV vaccine hesitancy on Reddit across the COVID-19 pandemic

Seok Won Jin[1*¶], Seojin Kim[2¶], Chad Melton[3], Sohye Lee[4], Yong Yang[5], Myounggyu Won[6]

[1] School of Social Work, The University of Memphis, Memphis, Tennessee, U.S.A.; Department of Neurology, University of Tennessee Health Science Center, Memphis, U.S.A. E-mail: sjin1@memphis.edu

[2] Department of Computer Science, North Carolina State University, Raleigh, North Carolina, U.S.A. E-mail: skim253@ncsu.edu

[3] Oak Ridge National Laboratory, Oak Ridge, Tennessee, U.S.A. E-mail: meltonca@ornl.gov

[4] Loewenberg College of Nursing, The University of Memphis, Memphis, Tennessee, U.S.A. E-mail: Sohye.Lee@memphis.edu

[5] School of Public Health, The University of Memphis, Memphis, Tennessee, U.S.A. E-mail: yyang15@memphis.edu

[6] Department of Computer Science, The University of Memphis, Memphis, Tennessee, U.S.A. E-mail: mwon@memphis.edu

* Corresponding author: Seok Won Jin, Ph.D., M.S.W., M.A., E-mail: sjin1@memphis.edu, ORCID ID: 0000-0003-1991-9335.

¶ These authors contributed equally to this work and share first authorship.

# Abstract

**Background**

Human papillomavirus (HPV) causes six types of cancer, yet U.S. HPV vaccine uptake remains suboptimal, which has been associated with vaccine hesitancy. The COVID-19 pandemic may have exacerbated hesitancy, but few studies have examined HPV vaccine hesitancy before, during, and after the pandemic. Measuring hesitancy on social media relies on manual coding; open-weight large language models (LLMs) may reduce this burden. We compared HPV vaccine hesitancy on Reddit across these periods and assessed how consistently open-weight LLMs classify it.

**Methods**

In this retrospective study, we collected 10,195 HPV-related entries from 27 Reddit communities and retained 7,687 after relevance screening. Entries were assigned to pre-COVID (January 2018–January 2020), COVID (February 2020–May 5, 2023), and post-COVID (May 6, 2023–December 2024) periods. Four open-weight LLMs classified confidence and complacency hesitancy as defined in the 3Cs (confidence, complacency, convenience) model. Models were validated against two coders on 100 held-out entries.

**Results**

Hesitancy declined from 29.6% (95% CI 27.5–31.7) pre-COVID to 25.2% (23.6–26.8) during COVID and 21.5% (20.1–23.0) post-COVID; all four models showed this decline. The COVID-period decline mostly reflected a shift in community mix; the post-COVID decline did not. Hesitancy halved in medical communities but remained high in vaccine-focused communities. Replies to hesitant comments were more often hesitant, but no more than expected from shared community and period. Ensemble–coder kappa was 0.38 and 0.46 for confidence (coder–coder 0.24) and 0.03 and 0.18 for complacency.

**Conclusions**

Small open-weight LLMs guided by the 3Cs model may be a promising approach to monitoring HPV vaccine hesitancy on social media, particularly confidence hesitancy. Complacency classification needs clearer coding frameworks and validation.

# Introduction

Human papillomavirus (HPV) is one of the most common sexually transmitted infections in the United States (U.S.) [1]. HPV causes precancers and six types of cancer, namely cancers of the cervix, vagina, vulva, penis, anus, and oropharynx (the back of the throat), thus posing a major public health threat [2]. Since HPV vaccines were licensed in the U.S. for females in 2006 and for males in 2009 [3,4], HPV vaccine uptake has gradually increased, and cervical precancers and cervical cancer have declined among young women [5,6]. However, uptake remains suboptimal: in 2025, only 63.4% of adolescents aged 13–17 years were up to date with the HPV vaccination series [7], below the Healthy People 2030 target of 80% for adolescents aged 13–15 years [8].

Vaccine hesitancy is a key barrier to HPV vaccination uptake [9]. According to a recent Cochrane qualitative evidence synthesis, drivers of HPV vaccine hesitancy include limited knowledge, perceptions of the vaccine’s risks and benefits, social and cultural influences, and trust in health systems [10]. The World Health Organization (WHO) Strategic Advisory Group of Experts (SAGE) Working Group defined vaccine hesitancy as delay in acceptance or refusal of vaccines despite the availability of vaccination services [11]. The SAGE Working Group’s 3Cs model, named for its three factors, posits that vaccine hesitancy is influenced by confidence, complacency, and convenience [11]. Vaccine hesitancy is complex and context specific, and it varies by time, place, and vaccine on a continuum between full acceptance and outright refusal [11]. Several studies have suggested that the COVID-19 pandemic exacerbated vaccine hesitancy, and that attitudes toward COVID-19 vaccines may have spilled over to other vaccines [12–14]. However, little is known about how HPV vaccine hesitancy changed during this period.

Therefore, further investigation of trends in HPV vaccine hesitancy before, during, and after the pandemic is warranted.

As social media use has grown rapidly over the past two decades, discourse about HPV vaccination has also spread online [15]. Reddit, for example, is among the largest online discussion platforms, with about 130 million daily active unique visitors worldwide in 2026 [16], and about one in four U.S. adults report using it [17]. Reddit hosts anonymous, long-form conversations within topic-specific communities (i.e., subreddits) and preserves entire discussion threads [18]. These features allow public health professionals to follow vaccine-related conversations over time and to compare them across communities [18]. In addition, whereas several major platforms, including X (formerly Twitter), restricted researchers’ access to their application programming interfaces (APIs) or began charging for it after 2023 [19,20], Reddit continued to provide free API access for non-commercial research, provided that users complied with its Data API Terms [21].

Despite its usefulness, social media discourse has been difficult to use for measuring vaccine hesitancy. Social media data are unstructured and context dependent, and users of any one platform do not represent the wider population [17]. In addition, analyzing these data has required manual coding by humans, which is labor intensive and time consuming, whereas social media datasets can range from thousands to millions of posts [22]. Coding typically involves multiple coders who code independently and then resolve discrepancies through iterative discussion [23]. Agreement between coders tends to be low, especially when they code complex concepts such as attitudes toward vaccination [24].

Automated methods, such as machine learning classifiers trained on manually labeled posts, have been developed to reduce this burden [22,24]. Large language models (LLMs) offer another option. Gilardi et al. demonstrated that zero-shot LLMs, which are given task instructions but no labeled examples, matched or exceeded crowd workers in text annotation [25]. Multiple studies have shown that LLMs can classify vaccine sentiment, stance, and 3Cs-based hesitancy in social media posts accurately with little or no labeled data [26–29]. However, analyzing large social media datasets with commercial LLMs can be costly [26]; their performance varies across models, platforms, and constructs [30,31]; and there is no standard practice for applying them [32]. These limitations hinder public health professionals from monitoring changes in vaccine hesitancy across locations and over time in near real time, and from responding promptly to vaccine-related events and the rapid spread of misinformation and disinformation [22]. Thus, open-weight LLMs, guided by a theoretical framework, may provide an accessible alternative, but their consistency in classifying specific dimensions of vaccine hesitancy requires evaluation.

This study aimed to compare HPV vaccine hesitancy on Reddit before, during, and after the COVID-19 pandemic, using open-weight LLMs guided by the WHO SAGE 3Cs model. We addressed the following research questions: (1) How did the prevalence of HPV vaccine hesitancy on Reddit change across the pre-COVID, COVID, and post-COVID periods? (2) How consistently can open-weight LLMs, prompted with the 3Cs model definitions, classify hesitancy dimensions in HPV-related Reddit entries? In exploratory analyses, we also asked (3) whether these trends differed by type of Reddit community and (4) whether replies were more often hesitant when their parent comment was hesitant.

# Materials and methods

## Study design and ethics statement

This retrospective observational study involved secondary analysis of publicly available Reddit posts and comments. The University of Memphis Institutional Review Board determined that the study was exempt from IRB review (IRB ID: PRO-FY2025-444). No participants were directly recruited or contacted, and individual informed consent was not obtained. Author names were stored only as SHA-256 hashes. All analyses used the original text; where this article quotes posts as examples, the quotations are paraphrased so that they cannot be traced to their authors. We followed the STROBE guideline for observational studies [33] and the TRIPOD-LLM guideline for studies using large language models [32]; completed checklists are in S1 and S2 Checklists.

## Data source and collection

Posts and comments were collected through the Reddit API with PRAW, the Python Reddit API Wrapper [34], on June 29, 2026. For each of 27 subreddits, we retrieved the top (all time), hot and new listings, merged them by post ID, and expanded each post’s comment tree, resolving up to 32 “load more comments” nodes per post. A post’s text was its title and body combined. The dataset is a snapshot of available content; previously deleted or removed comments could not be retrieved.

Subreddits were grouped into five categories before collection (Table 1), and each category used its own inclusion rule. An entry was kept if its text matched at least one keyword, case-insensitive and on word boundaries. In HPV-focused communities the topic is given by the community, so a vaccine term was required; in vaccine-focused and medical communities an HPV term was required. Each record kept the subreddit, text, flair, timestamp (UTC), score (upvotes minus downvotes), entry ID, entry type (post or comment) and, for replies to another comment, the parent comment’s ID.

**Table 1. Subreddits and inclusion keywords by collection category.**

| Category | Subreddits | Kept if the text mentions |
| --- | --- | --- |
| HPV-focused | HPV, PreCervicalCancer, Warts, CervicalCancer | A vaccine term: HPV vaccine, HPV shot, vaccine, vaccines, vaccination, vaccinations, vaccinated, vax, vaxxed, unvaxxed, anti-vaccine, antivaccine, anti-vax, antivax, pro-vax, immunization, Gardasil, Cervarix, jab, shot |
| Vaccine-focused | VACCINES, vaxxhappened, Vaccine, antivax, DebateVaccines, unvaccinated, skeptic, StopMandatoryVaccine | An HPV term: HPV, human papillomavirus, HPV vaccine, HPV shot, Gardasil, Cervarix |
| Medical | AskDocs, medicine, PeterAttia, HeadandNeckCancer, Health, ScienceBasedParenting, HNSCC | An HPV term: HPV, human papillomavirus, HPV vaccine, HPV shot, Gardasil, Cervarix |
| Women’s health | TwoXChromosomes, TheGirlSurvivalGuide, WomenOver40, AskWomenOver30 | A vaccine term: vaccine, vaccines, vaccination, vaccinations, vaccinated, immunization, jab, shot |
| General social | MensRights, AskGaybrosOver30, AskConservatives, askgaybros | An anti- or pro-vaccine term: anti-vaccine, antivaccine, anti-vax, antivax, pro-vax |

Entries were assigned to three periods by posting date: pre-COVID (January 1, 2018 to January 31, 2020), COVID (February 1, 2020 to May 5, 2023) and post-COVID (May 6, 2023 to December 31, 2024). The COVID period began at the start of the month after the WHO declared COVID-19 a public health emergency of international concern (January 30, 2020) [35] and ended on May 5, 2023, when WHO declared that it no longer constituted one [36]. Because Reddit listings are capped and content is deleted over time, a new collection would not return the same set; the collected snapshot (June 29, 2026) is the reference corpus.

## Corpus construction and preprocessing

Entries outside the study window, with no readable date, with an empty body or with a duplicate ID were removed, and the remainder was screened for relevance. Before classification, entries whose text duplicated another entry’s were removed. Fig 1 gives the counts at each step. Texts were truncated to their first 3,000 characters before classification, which affected 232 of the 7,145 model-classified entries (3.2%).

**Fig 1. Flow diagram of corpus construction. 10,195 entries collected; 2,476 removed as not relevant; 7,719 relevant entries; 32 removed as duplicate text; 7,687 entries in the final corpus.**

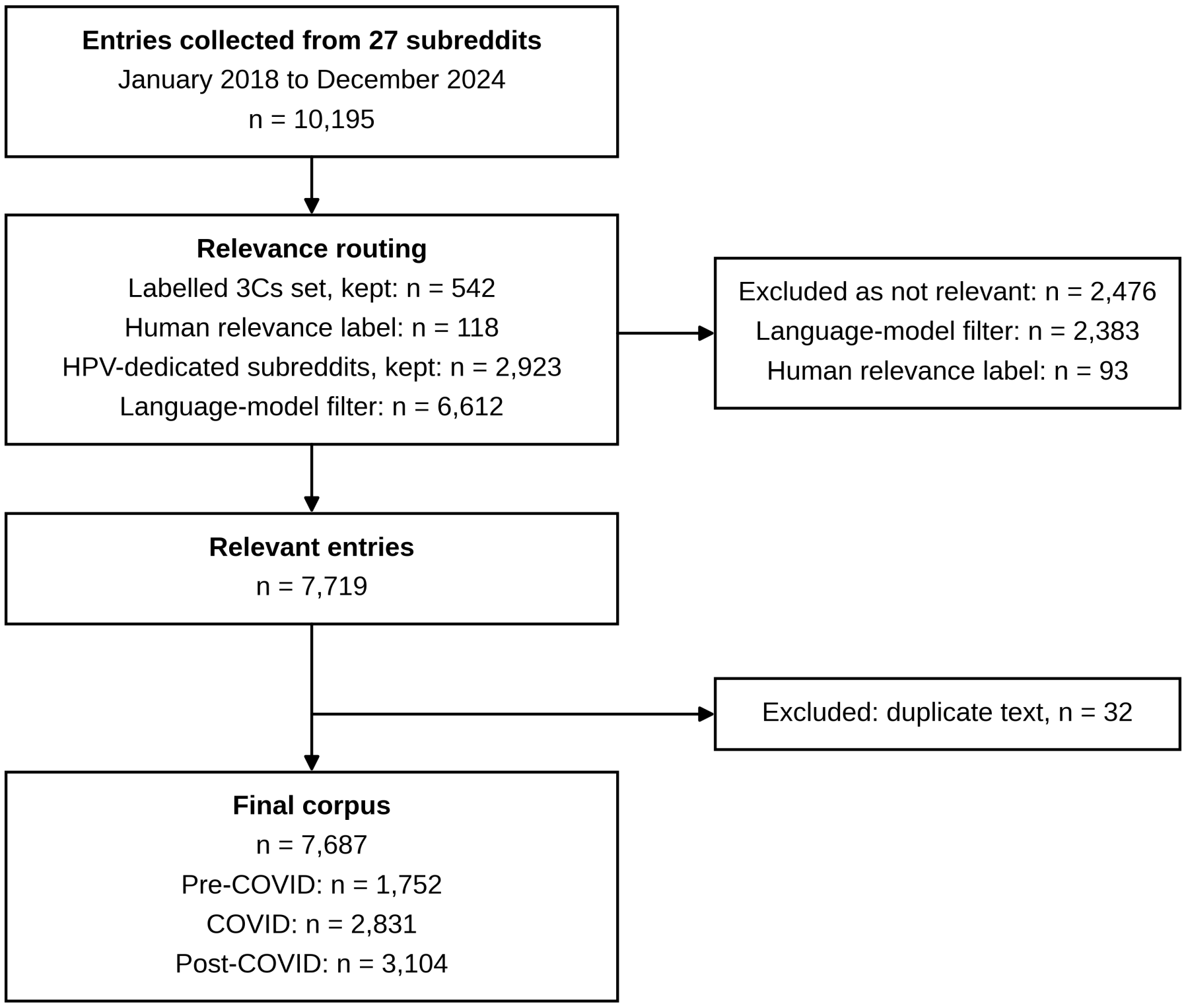

## Relevance filter

Because keyword matching also admits entries that are not about HPV, entries were screened for relevance before classification. An entry was relevant if it was about HPV in any way, including infection, testing, warts, related cancers or the HPV vaccine, regardless of stance. The 542 entries in the labeled set (described below) were retained without screening. Entries from HPV-dedicated subreddits (HPV, PreCervicalCancer, Warts) were retained without model screening (n

= 2,923), because comments there often discuss HPV or its vaccine without naming it; the eight such entries labeled not relevant in the validation set were removed. Other entries were screened by an ensemble of the four models used for classification.

Each model answered one zero-shot question: “Is this post about HPV (human papillomavirus) in any way, including HPV infection, testing, related conditions such as warts or cervical cancer, or the HPV vaccine? Answer No if HPV is not part of the topic, for example a post only about COVID-19 vaccines or vaccines in general.” Each model’s probability of answering “Yes” was averaged, and an entry was kept if this average reached a cut-off. Because discarding relevant entries biases prevalence more than keeping a few irrelevant ones, the cut-off was set to keep at least 95% of relevant entries in a validation set.

The relevance validation set comprised 200 entries under 1,000 characters, balanced at 100 relevant and 100 not relevant and selected to fill both classes rather than sampled at random. The first author (SJ) labeled each entry for HPV relevance, and the labels were revised in two rounds after reviewing disagreements with the models. Performance was estimated by cross-validation, with the cut-off chosen inside training folds.

## Annotation framework and human coding

Hesitancy was coded on the confidence and complacency dimensions of the WHO 3Cs model [11]. Each dimension was coded separately as present on its hesitant pole, present on its non-hesitant pole, or not applicable. The hesitant pole of confidence is a lack of trust in the vaccine’s safety or effectiveness (coded −1); the hesitant pole of complacency is the view that HPV is low risk, so vaccination is unnecessary (coded +1). Throughout this article, an entry on the hesitant pole of confidence is described as showing confidence hesitancy, and an entry on the hesitant pole of complacency as showing complacency hesitancy. In the corpus analyses each dimension was reduced to hesitant versus not hesitant, with the opposite pole and not applicable both counted as not hesitant. Classifier evaluation on the labeled set used only entries coded on that dimension. Convenience was coded but not analyzed, because only 17 of the 176 entries coded for it were not hesitant. All coders worked from the definitions of these dimensions in MacDonald et al. [11].

The labeled set comprised 542 entries from the pre-COVID and post-COVID periods. Within each period, entries were sorted by score and sampled at random from the top and from the bottom of the distribution, that is, from heavily upvoted and heavily downvoted entries. The first author, a vaccine hesitancy researcher, coded these entries; 255 entries were coded for confidence and 203 for complacency. This set was used to develop the prompts and set the classification thresholds, and some of its labels were revised after reviewing model output.

The classifier was therefore validated on a separate test set of 100 entries that were not in the labeled set and played no part in development. Sampling was stratified by subreddit and period, favoring cells underrepresented in the labeled set (which contained no COVID entries), with the COVID period weighted 1.5 times (72 COVID, 21 post-COVID and 7 pre-COVID entries). Two coders labeled these entries independently and without access to model output: the first author (SJ; coder 1), who had also coded the labeled set, and a second coder (coder 2) who had no role in developing the prompts or coding the labeled set.

## Large language model classification

Four open-weight instruction-tuned models from four developers (Microsoft, Google, Alibaba and OpenAI) were used so that results do not depend on a single model family: Phi-4-mini-instruct (3.8 billion parameters) [37], Gemma 4 E4B (4.5 billion effective and 8 billion total parameters including embeddings) [38], Qwen3.5-9B (9 billion) [39] and gpt-oss-20b (21 billion total and 3.6 billion active parameters, MXFP4 weights) [40]. All ran on one NVIDIA L40S GPU (48 GB).

Classification was zero-shot, with one Yes/No question per dimension about one entry at a time. The entry was placed between triple quotes after a fixed instruction to answer with one word. The answer position was prefilled in each model’s chat format with reasoning output disabled, so that the next token is the answer, and no text was generated. The model output was the probability of “Yes” relative to “Yes” plus “No”. Because a vocabulary holds several tokens for each word (for example with and without a leading space or a capital letter), probabilities were summed over all tokens for “Yes” and for “No”.

The main prompt (definition) asks whether the entry shows the dimension and states its definition. Two variants were run on the labeled set for comparison: a naive prompt with the bare question, and a facet prompt that splits each dimension into sub-questions and counts the entry as hesitant if any sub-question is answered yes. Prompt texts are given in S1 Text. The prompts were drafted by the co-first author (SK) based on the 3Cs model definitions and reviewed by the first author (SJ). The definition prompts followed the broader WHO SAGE definitions rather than the coding rules described above: the confidence prompt also asked about trust in health services and in the motives of policymakers and companies, and the complacency prompt counted an entry as hesitant if it treated the risk of HPV or HPV-related cancer as low or treated vaccination as unnecessary, whereas the coding rule describes the view that HPV is low risk, so vaccination is unnecessary. The prompts were not changed after this difference was noted, and results are reported as run. Results are reported for each model and for an ensemble that classified an entry as hesitant on a dimension when at least half of the four models did, that is, a majority vote in which a tie counts as hesitant.

## Thresholds and prevalence calibration

Each model turns its probability into a hesitant or not-hesitant label with a threshold. Because the aim is to estimate rates, each threshold was set so that, among the labeled entries the first author coded on that dimension, the share of entries the model labels hesitant equals the share the first author labeled hesitant (a matched threshold). The 542 labeled entries entered all analyses with their human labels in place of any model output.

## Validation

On the labeled set we report ROC-AUC, and precision, recall and macro-F1 at a probability cut-off of 0.5 (the corpus analyses used the matched thresholds instead). On the test set, the thresholds fixed on the labeled set were used without adjustment. We computed ROC-AUC against each coder with 95% bootstrap confidence intervals (CIs), and tested whether the predicted hesitancy rate differed from each coder’s rate (95% bootstrap confidence interval of the difference excluding zero). Agreement between coders, and between each coder and each model, was measured as raw agreement (the proportion of entries labeled alike), Cohen’s kappa and Gwet’s AC1 [41], which, unlike kappa, is not depressed when one category is rare.

## Statistical analysis

### *Hesitancy rates, standardization and interrupted time series*

Hesitancy on either dimension was compared across the three periods in three ways: period rates, period odds ratios and an interrupted time series of monthly rates. Period rates are given with Wilson 95% confidence intervals, both crude and directly standardized to the pre-COVID subreddit mix. Period odds ratios were estimated by logistic regression adjusted for entry type, with and without subreddit fixed effects. Standardization and the fixed effects separate changes in what was posted from changes in where it was posted. Monthly rates were fitted with a segmented binomial regression weighted by the number of entries per month, allowing changes in level and slope at February 2020 and May 2023 (all of May 2023 was assigned to the post-COVID segment), with the monthly share of vaccine-focused entries as a covariate; residual autocorrelation was checked before interpreting $p$-values.

### ***Community type***

Trends were compared across the five collection categories (Table 1) with a logistic model including a period by category interaction (reference: vaccine-focused communities, pre-COVID), adjusted for entry type, with standard errors clustered by reply chain (entries linked through recorded parent comments); categories with fewer than 30 entries in any period were omitted.

### ***Parent-reply association***

Because a reply’s parent is recorded only when it is another comment, replies were paired with parent comments. The association was the difference in the share of hesitant replies under hesitant and non-hesitant parents. It was compared with a shuffled baseline in which each reply received a random parent from the same subreddit and period (200 draws) and tested in a logistic model with a period interaction, subreddit fixed effects and standard errors clustered by reply chain; subreddits in which all paired replies had the same label were excluded from this model, because their fixed effects cannot be estimated. Because replies that quote their parent may be classified alike, the comparison with the shuffled baseline was repeated for pairs with low word overlap and no quotation (500 draws).

### ***Sensitivity analyses***

All analyses were repeated for each model. To test whether the trends depend on whose labels set the thresholds, each model’s threshold was also reset so that its hesitancy rate on the test set matched coder 1’s rate and, separately, coder 2’s rate, and the period rates were recomputed. Coder-matched thresholds were the quantiles of each model’s scores for the 100 test entries, from the corpus scoring run, at one minus the coder’s hesitancy rate. Tests were two-sided at alpha = 0.05, except that shuffled-baseline *p*-values are one-sided (the proportion of shuffled draws at least as large as the observed difference); no correction for multiple comparisons was applied, and analyses beyond the period rates are treated as exploratory.

### *Agreement among models*

Agreement among the four models on the model-classified entries was summarized with Fleiss’ kappa [42] and Gwet’s AC1, overall and by period, with 1,000-sample bootstrap confidence intervals, and with pairwise Cohen’s kappa.

### *Software and code availability*

Analyses used Python 3.12 with PyTorch 2.15.0 [43], Transformers 5.22.1 [44], kernels 0.17.2 [45], pandas 3.1.0 [46], scikit-learn 1.9.1 [47] and statsmodels 0.15.0 [48]. Code, package versions, prompts, labels and model outputs (de-identified) are available at https://github.com/SeojinSeojin/3cs-hpv-artifact, archived at Zenodo (https://doi.org/10.5281/zenodo.24869673).

# Results

## Corpus description

Of the 10,195 collected entries, 7,687 formed the final corpus after the relevance filter removed 2,476 and 32 duplicate texts were dropped (Fig 1). The relevance filter removed a larger share of the entries collected in the COVID period (37.8%) than of those collected in the pre-COVID (17.0%) or post-COVID (11.1%) periods. The mix of communities shifted over time: vaccine-focused communities supplied 49.0% of pre-COVID entries but 18.7% of post-COVID entries, while HPV-focused communities rose from 13.0% to 57.0% (Table 2).

**Table 2. Characteristics of the HPV-related Reddit corpus by period.**

| Characteristic | Pre-COVID, n (%) | COVID, n (%) | Post-COVID, n (%) |
| --- | --- | --- | --- |
| Total entries | 1,752 | 2,831 | 3,104 |
| Posts | 404 (23.1) | 650 (23.0) | 742 (23.9) |
| Comments | 1,348 (76.9) | 2,181 (77.0) | 2,362 (76.1) |
| HPV-focused | 228 (13.0) | 1,061 (37.5) | 1,768 (57.0) |
| Vaccine-focused | 859 (49.0) | 713 (25.2) | 579 (18.7) |
| Medical | 519 (29.6) | 976 (34.5) | 644 (20.7) |
| Women’s health | 146 (8.3) | 81 (2.9) | 113 (3.6) |

Percentages are of all entries in the period. No general-social entries remained after the relevance filter.

## Relevance filter performance

The relevance filter kept nearly all relevant entries while admitting few irrelevant ones: on the 200-entry validation set the model ensemble reached recall 0.95, precision 0.99 and F1 0.97, and each model reached F1 of 0.95 or higher (S1 Table).

## Classifier performance on the labeled set

All four models separated hesitant from non-hesitant entries well on the labeled set, with ROC-AUC of 0.87 or higher on both dimensions (Table 3). No model was best on both: Qwen3.5-9B had the highest ROC-AUC for confidence (0.916) and gpt-oss-20b for complacency (0.941). The naive and facet prompts are compared in S2 Table.

**Table 3. Classifier performance on the labeled set (definition prompt).**

| Dimension | Model | ROC-AUC | Precision | Recall | Macro-F1 |
| --- | --- | --- | --- | --- | --- |
| Confidence | Phi-4-mini-instruct | 0.899 | 0.772 | 0.785 | 0.788 |
| | Qwen3.5-9B | 0.916 | 0.906 | 0.636 | 0.788 |
| | Gemma 4 E4B | 0.910 | 0.864 | 0.785 | 0.838 |
| | gpt-oss-20b | 0.874 | 0.806 | 0.653 | 0.756 |
| Complacency | Phi-4-mini-instruct | 0.896 | 0.617 | 0.794 | 0.763 |
| | Qwen3.5-9B | 0.912 | 0.833 | 0.635 | 0.808 |
| | Gemma 4 E4B | 0.919 | 0.827 | 0.683 | 0.824 |
| | gpt-oss-20b | 0.941 | 0.753 | 0.873 | 0.856 |

Precision, recall and macro-F1 at a probability cut-off of 0.5. ROC-AUC does not depend on a threshold.

## Agreement on the held-out test set

On the held-out test set, agreement varied by dimension and agreement measure (Table 4). For confidence, the two coders classified 24% and 20% of entries as hesitant, compared with 25% for the ensemble; the ensemble rate was not statistically different from either coder’s rate. Agreement between the ensemble and each coder exceeded agreement between the two coders on all three measures (kappa 0.38 and 0.46 versus 0.24; AC1 0.63 and 0.71 versus 0.60), although for two individual models, raw agreement and AC1 with coder 1 were slightly below the coder–coder values. Across the individual models and both coders, mean kappa was 0.38 (AC1 0.67), compared with 0.24 (AC1 0.60) between coders. Test-set ROC-AUC (0.69–0.88 depending on model and coder) was lower than on the labeled set (0.87–0.92).

**Table 4. Agreement and performance on the 100-entry test set.**

| Measure | Confidence | Complacency |
| --- | --- | --- |
| Hesitancy rate: coder 1 / coder 2 | 24% / 20% | 6% / 21% |
| Hesitancy rate: ensemble | 25% | 12% |
| Coder 1 vs coder 2: agreement, kappa, AC1 | 0.74, 0.24, 0.60 | 0.83, 0.31, 0.78 |
| Coder 1 vs ensemble: agreement, kappa, AC1 | 0.77, 0.38, 0.63 | 0.84, 0.03, 0.81 |
| Coder 2 vs ensemble: agreement, kappa, AC1 | 0.81, 0.46, 0.71 | 0.77, 0.18, 0.68 |
| Coders vs each model, mean: agreement, kappa, AC1 | 0.79, 0.38, 0.67 | 0.81, 0.06, 0.76 |
| ROC-AUC vs coder 1 (range of four models) | 0.69–0.74 | 0.35–0.55 |
| ROC-AUC vs coder 2 (range of four models) | 0.76–0.88 | 0.67–0.73 |
| ROC-AUC on labeled set (range of four models) | 0.87–0.92 | 0.90–0.94 |

Ensemble: hesitant if at least two of four models said so. Thresholds were fixed on the labeled set.

For complacency, the two coders differed substantially in the frequency of hesitant labels (6% versus 21%), with only five entries classified as hesitant by both. Of the 17 entries on which the coders disagreed, 16 were labeled hesitant by coder 2 only. The ensemble rate of 12% fell between the coder rates and was not statistically different from either (difference from coder 2 −9 points, 95% CI −18 to 0), but this does not establish agreement on individual entries. Raw agreement and AC1 between coders and individual models averaged 0.81 and 0.76, respectively, versus 0.83 and 0.78 between coders; Cohen’s kappa was low for human–model comparisons (0.03–0.18 for the ensemble comparisons in Table 4). ROC-AUC ranged from 0.35 to 0.55 against coder 1, whose six hesitant labels yielded wide 95% bootstrap confidence intervals (as wide as 0.21–0.85), and from 0.67 to 0.73 against coder 2. Substantial disagreement between human coders limits the interpretation of model performance against either coder as a reference standard.

## Agreement among the models

The four models agreed substantially on confidence and moderately on complacency (Table 5). On the 7,145 model-classified entries, the average proportion of agreeing model pairs was 0.89 for confidence and 0.90 for complacency. Fleiss’ kappa was 0.63 (95% CI 0.61–0.65) for confidence and 0.43 (0.41–0.46) for complacency, and Gwet’s AC1 was 0.84 (0.84–0.85) and 0.89 (0.88–0.89). Agreement was similar in each period, with Fleiss’ kappa between 0.62 and 0.63 for confidence and between 0.39 and 0.47 for complacency. Pairwise Cohen’s kappa ranged from 0.59 to 0.71 for confidence and from 0.35 to 0.54 for complacency (S3 Table).

**Table 5. Agreement among the four models on the model-classified entries.**

| Dimension | Period | N | Observed agreement | Fleiss’ kappa (95% CI) | Gwet’s AC1 (95% CI) |
| --- | --- | --- | --- | --- | --- |
| Confidence | All | 7,145 | 0.890 | 0.628 (0.611–0.645) | 0.844 (0.835–0.852) |
| | Pre-COVID | 1,484 | 0.875 | 0.634 (0.603–0.666) | 0.810 (0.789–0.830) |
| | COVID | 2,831 | 0.889 | 0.631 (0.603–0.658) | 0.841 (0.827–0.855) |
| | Post-COVID | 2,830 | 0.899 | 0.618 (0.590–0.648) | 0.863 (0.850–0.874) |
| Complacency | All | 7,145 | 0.904 | 0.432 (0.406–0.456) | 0.885 (0.878–0.892) |
| | Pre-COVID | 1,484 | 0.894 | 0.411 (0.361–0.461) | 0.871 (0.855–0.886) |
| | COVID | 2,831 | 0.900 | 0.471 (0.434–0.504) | 0.877 (0.865–0.887) |
| | Post-COVID | 2,830 | 0.914 | 0.388 (0.346–0.429) | 0.900 (0.891–0.909) |
| Either | All | 7,145 | 0.854 | 0.576 (0.561–0.593) | 0.777 (0.766–0.787) |
| | Pre-COVID | 1,484 | 0.845 | 0.596 (0.566–0.629) | 0.748 (0.723–0.774) |
| | COVID | 2,831 | 0.849 | 0.575 (0.550–0.599) | 0.766 (0.750–0.782) |
| | Post-COVID | 2,830 | 0.863 | 0.560 (0.535–0.588) | 0.801 (0.785–0.816) |

Observed agreement is the mean proportion of agreeing model pairs. Either: hesitant on confidence or complacency. Confidence intervals from 1,000 bootstrap resamples of entries.

## Trends in hesitancy across periods

Hesitancy declined across the three periods, from 29.6% (95% CI 27.5–31.7) pre-COVID to 25.2% (23.6–26.8) during COVID and 21.5% (20.1–23.0) post-COVID (Fig 2). Holding the subreddit mix at its pre-COVID composition removed most of the drop into the COVID period (standardized rate 28.2%) but not the drop to the post-COVID period (22.0%). Adding subreddit fixed effects moved the post-COVID odds ratio from 0.654 to 0.773. All four models showed the same direction, with pre- to post-COVID declines of 5.5 to 9.0 percentage points crude and 5.0 to 8.5 standardized (S4 Table).

**Fig 2. Crude and standardized hesitancy rates by period.** Hesitancy on either dimension, model ensemble. Standardized rates use the pre-COVID subreddit mix. Error bars on crude rates are Wilson 95% confidence intervals.

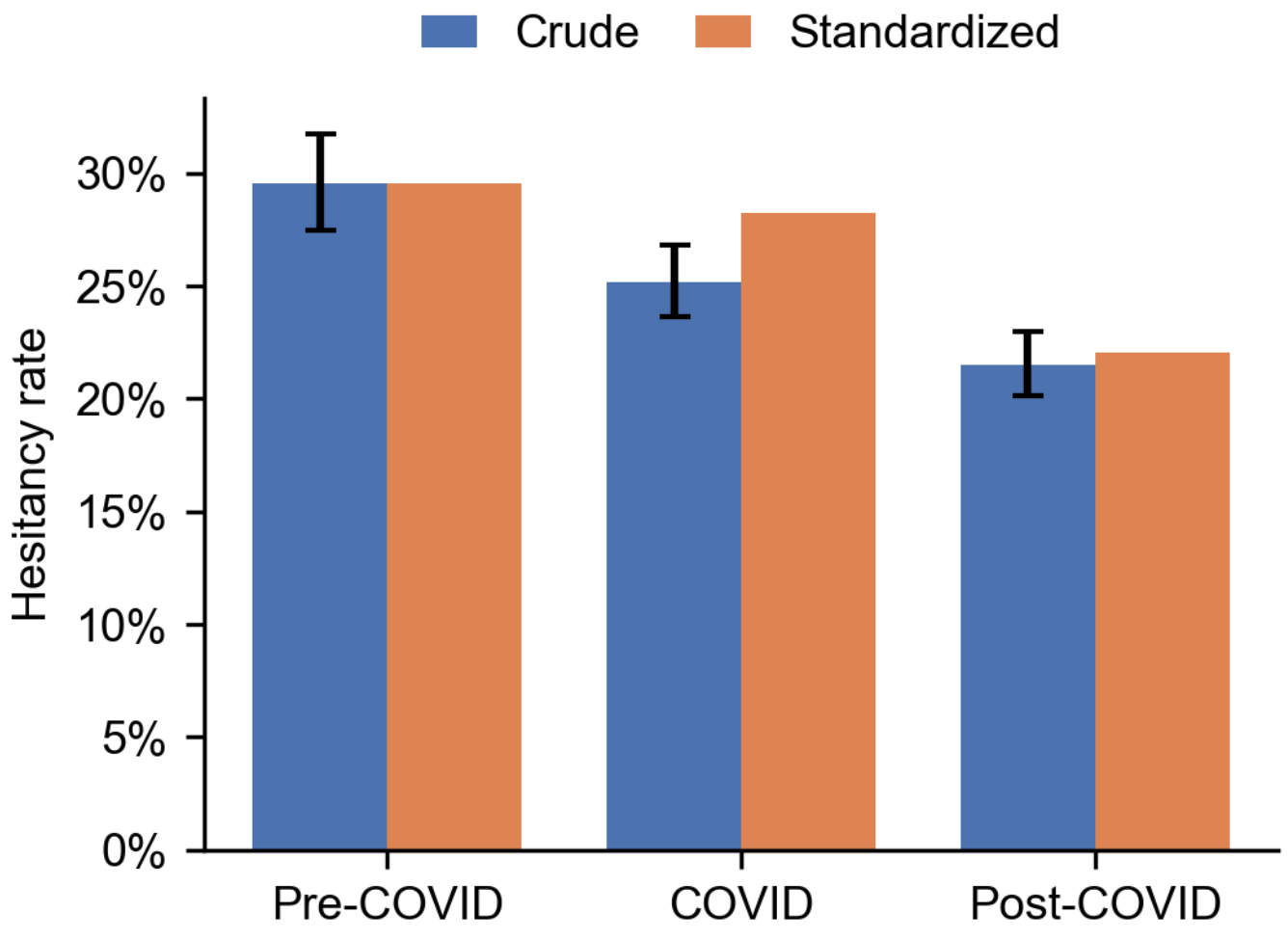

Both dimensions declined. In the four models, confidence hesitancy fell in each period, from 21.1–23.8% pre-COVID to 13.6–17.8% post-COVID, whereas complacency hesitancy was similar before and during COVID (9.3–11.0% and 8.6–11.8%) and lower afterwards (6.0–9.2%; all 7,687 entries; S4 Table, S1 and S2 Figs).

In the monthly series, hesitancy tracked the share of entries from vaccine-focused communities (coefficient 1.638 on the log-odds scale, $p < 0.001$; 84 months). Allowing for that share, there was no significant change at the start of COVID (level −0.213, $p = 0.17$; slope change 0.015 per month, $p = 0.18$), but at the start of the post-COVID period the level fell ($-0.348$, $p = 0.004$) and the slope changed by $-0.019$ per month ($p = 0.022$), leaving a post-COVID slope near zero (Fig 3). With individual models, the drop in level at the start of COVID was significant for two of the four models (S5 Table). Lag-1 residual autocorrelation was −0.15.

**Fig 3. Monthly hesitancy rate.** Three-month rolling rate, model ensemble, with the monthly share of vaccine-focused entries below. Dashed lines mark February 2020 and May 2023.

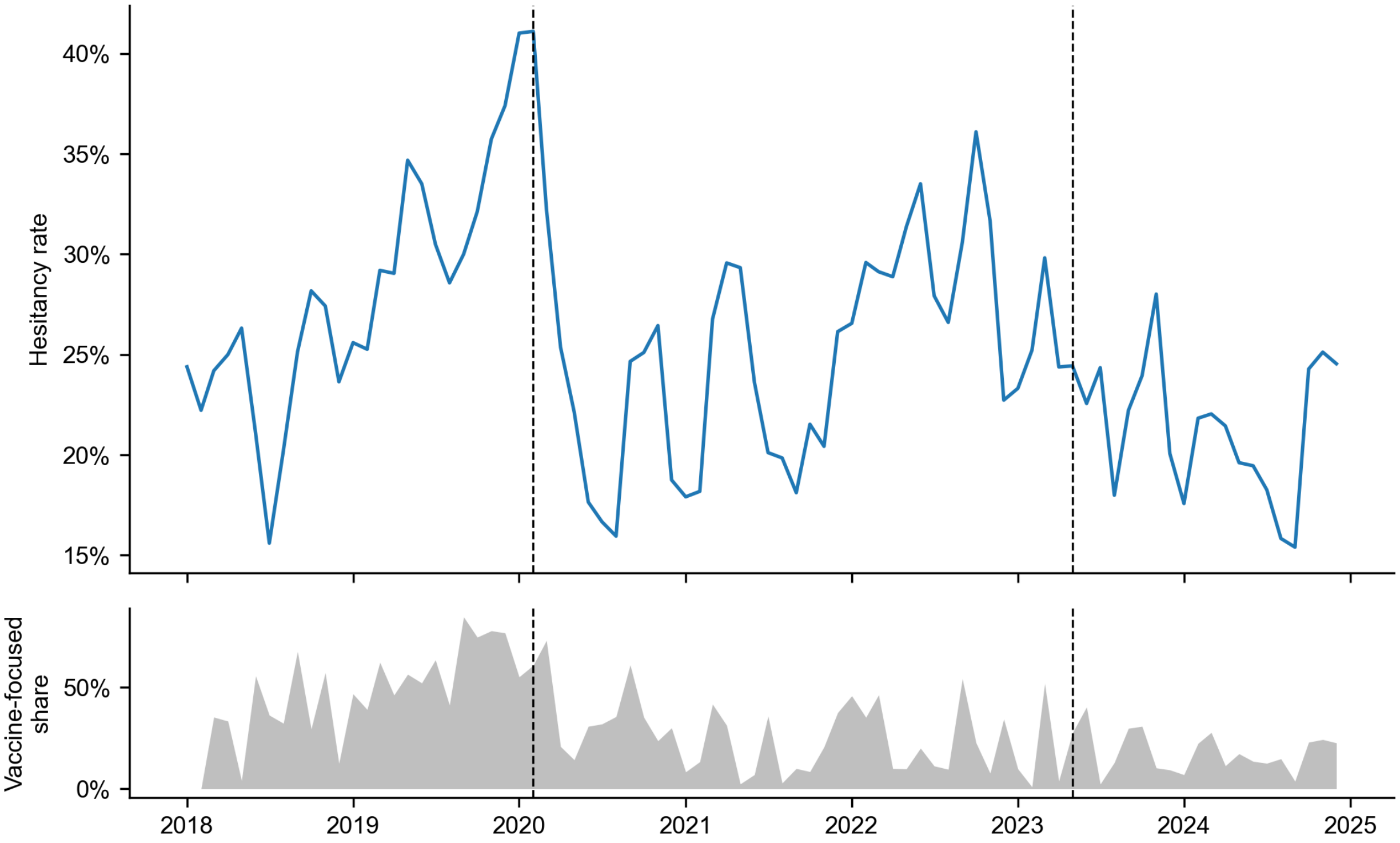

## Sensitivity to the coder used for thresholds

The direction and size of the decline were similar whichever coder’s rate was used to set the thresholds (Table 6, S6 Table). For hesitancy on either dimension, the ensemble rate fell from 28.9% pre-COVID to 20.2% post-COVID with thresholds matched to coder 1 and from 32.8% to 24.0% with thresholds matched to coder 2, changes of −8.6 and −8.9 percentage points crude and −7.7 and −8.0 standardized, against −8.0 and −7.5 with the main (labeled-set) thresholds. For confidence, the corresponding changes were −7.7 and −7.2 points crude, against −6.8. The level of complacency depended on the reference, with a pre-COVID ensemble rate of 8.6% under coder 1 and 20.3% under coder 2, but its pre- to post-COVID change was similar (−3.2 and −4.7 points crude, against −3.4). Across the four models, three references and both dimensions, every pre- to post-COVID change was negative, ranging from −3.8 to −9.5 points for confidence, −1.7 to −6.3 for complacency and −4.8 to −11.0 for either dimension (crude), and from −4.4 to −7.7, −1.9 to −5.0 and −5.0 to −9.0 (standardized).

**Table 6. Ensemble hesitancy rates by period under thresholds matched to each reference.**

| Dimension | Threshold matched to | Pre-COVID | COVID | Post-COVID | Change, crude | Change, std. |
|---|---|---|---|---|---|---|
| Confidence | Labeled set | 24.3 (22.4–26.4) | 20.3 (18.8–21.8) | 17.5 (16.2–18.9) | −6.8 | −7.1 |
| | Coder 1 | 25.1 (23.1–27.2) | 20.9 (19.4–22.4) | 17.4 (16.1–18.8) | −7.7 | −7.7 |
| | Coder 2 | 21.7 (19.9–23.7) | 17.4 (16.0–18.8) | 14.5 (13.3–15.8) | −7.2 | −6.9 |
| Complacency | Labeled set | 11.3 (9.9–12.9) | 11.5 (10.4–12.7) | 7.9 (7.0–8.9) | −3.4 | −3.5 |
| | Coder 1 | 8.6 (7.4–10.0) | 8.3 (7.3–9.3) | 5.4 (4.7–6.3) | −3.2 | −3.1 |
| | Coder 2 | 20.3 (18.4–22.2) | 21.5 (20.1–23.1) | 15.5 (14.3–16.8) | −4.7 | −4.8 |
| Either | Labeled set | 29.6 (27.5–31.7) | 25.2 (23.6–26.8) | 21.5 (20.1–23.0) | −8.0 | −7.5 |
| | Coder 1 | 28.9 (26.8–31.0) | 23.8 (22.3–25.4) | 20.2 (18.9–21.7) | −8.6 | −7.7 |
| | Coder 2 | 32.8 (30.7–35.1) | 29.5 (27.8–31.2) | 24.0 (22.5–25.5) | −8.9 | −8.0 |

Rates are % (95% CI). Labeled set: the main analysis, with each model’s threshold set so that its hesitancy rate on the labeled set equals the first author’s (SJ) rate on that set. Coder 1 and Coder 2: each model’s threshold set so that its hesitancy rate on the 100-entry test set equals that coder’s rate. Change: post-COVID minus pre-COVID, percentage points; standardized to the pre-COVID subreddit mix. The 542 labeled entries keep their human labels. Results for each model are in S6 Table.

## Hesitancy by community type

Trends differed by community type (Fig 4). Hesitancy in medical communities halved, from 21.6% pre-COVID to 10.6% post-COVID, and this trend differed significantly from that in vaccine-focused communities (interaction odds ratio 0.628, $p = 0.009$, during COVID; 0.380, $p < 0.001$, post-COVID). Vaccine-focused communities remained the most hesitant, at 40.4% to 44.7% across periods. HPV-focused communities rose from 13.2% to 19.6% during COVID and 18.4% post-COVID, although their trend did not differ significantly from that of vaccine-focused communities ($p = 0.20$ and 0.37). Women’s-health communities, with fewer entries, showed no significant difference in the ensemble; with one individual model, their post-COVID difference from vaccine-focused communities was significant (interaction odds ratio 0.424, $p = 0.030$; S5 Table).

**Fig 4. Hesitancy by community type and period.** Collection categories (Table 1), model ensemble. Error bars are Wilson 95% confidence intervals; cells with fewer than 30 entries are omitted.

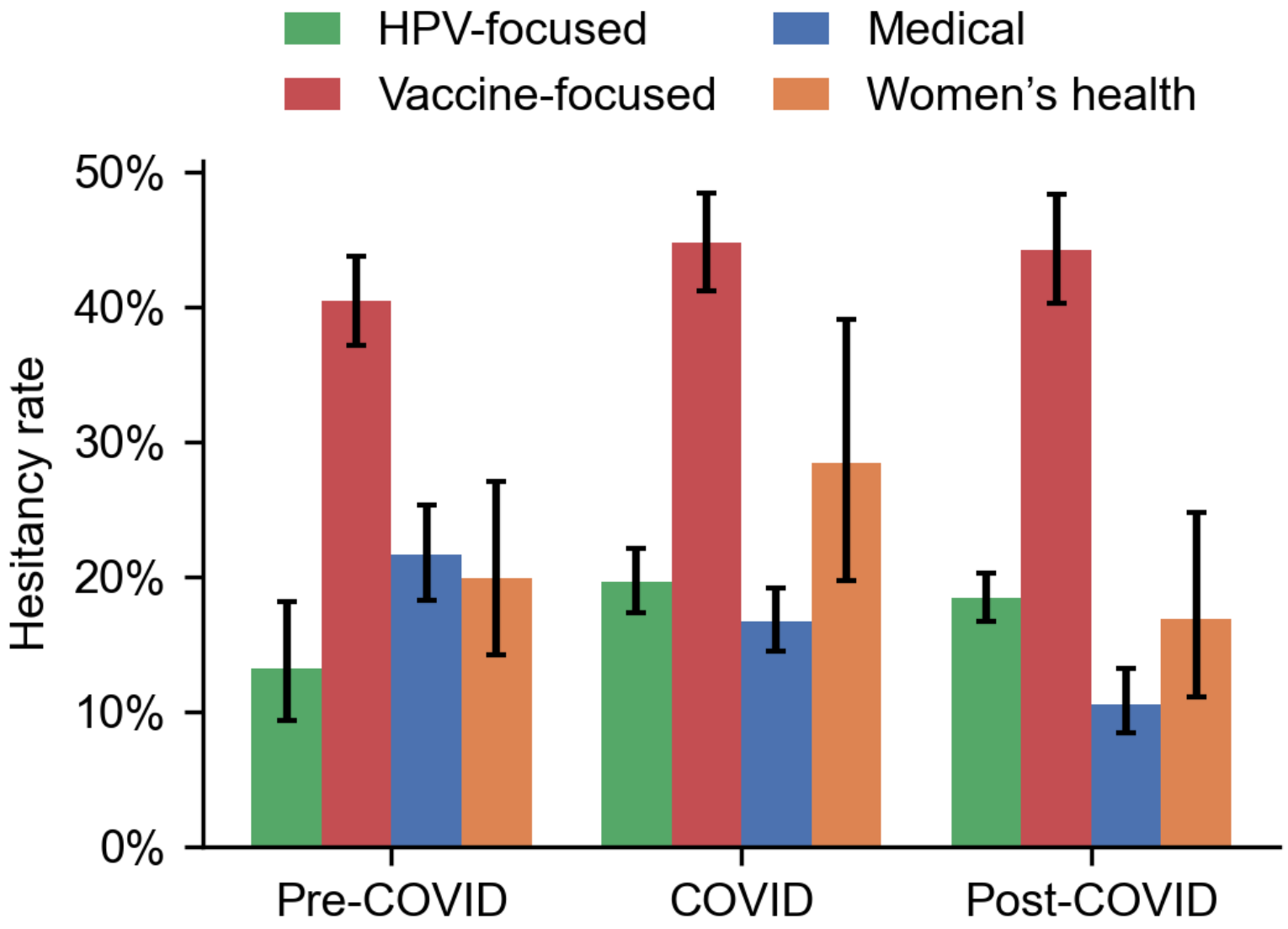

## Parent-reply association

Replies under hesitant parent comments were more often hesitant themselves (35.3% versus 21.5%, a difference of 13.8 percentage points, n = 1,493 pairs), and the difference grew from 5.6 points pre-COVID to 20.5 post-COVID. However, it was not larger than expected from shared subreddit and period: when each reply was given a random parent from the same subreddit and period, the expected difference was 11.1 points (95% of draws 6.5 to 16.2; excess 2.7 points, one-sided $p = 0.16$; Fig 5). In the logistic model, the odds ratio for a hesitant parent in the pre-COVID period was 0.99 ($p = 0.98$), and the interactions with the COVID and post-COVID periods were not significant ($p = 0.68$ and 0.16). Among pairs with low word overlap and no quotation, the observed difference (9.5 points) was below the shuffled baseline (11.1); among pairs with high overlap or quotation, it was higher than the shuffled-baseline mean (17.8 versus 10.3 points; one-sided $p = 0.028$).

**Fig 5. Observed parent-reply difference against the shuffled baseline.** Grey: distribution of the difference when each reply is given a random parent from the same subreddit and period (200 draws). Red: observed difference.

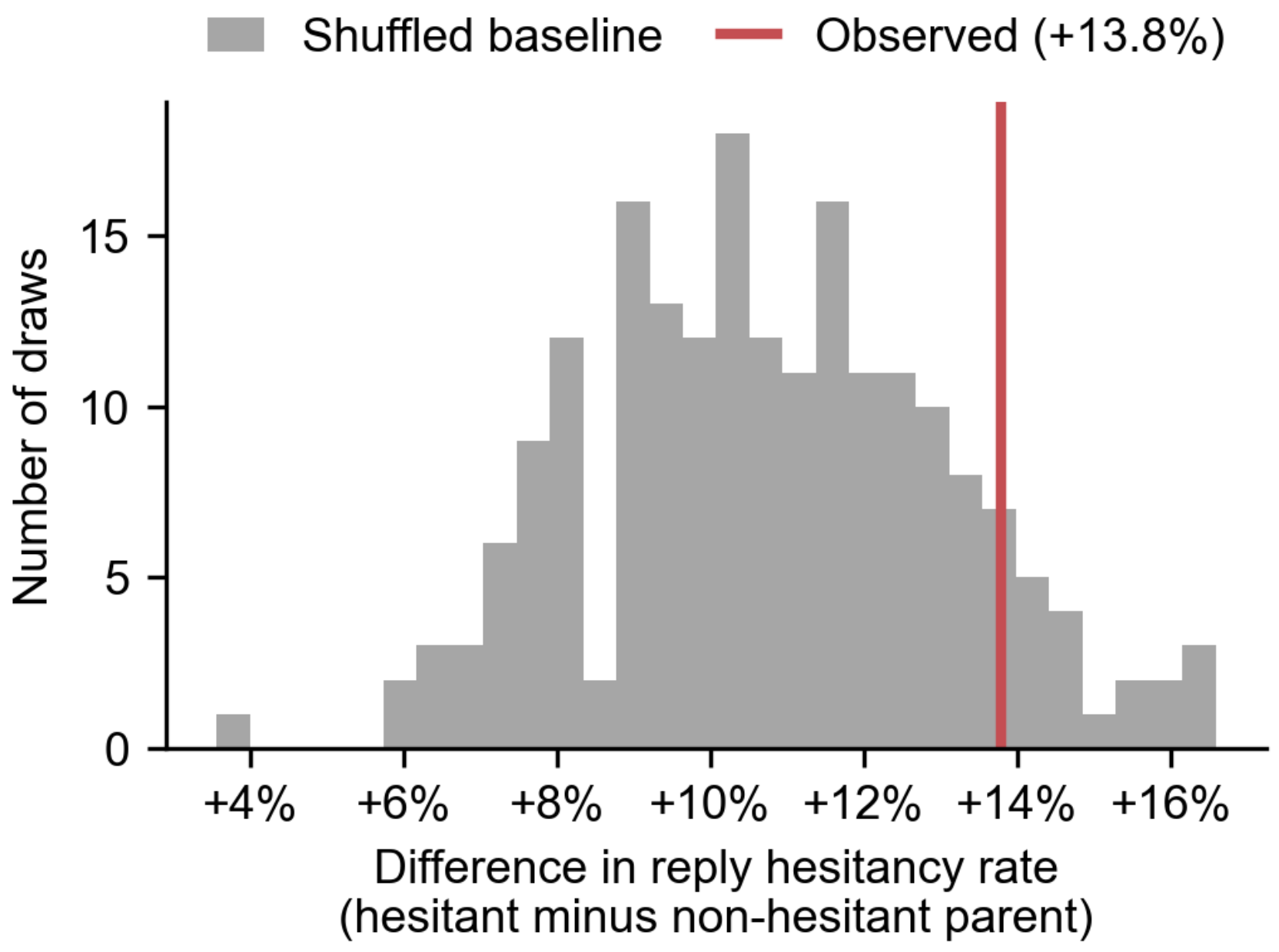

# Discussion

This study examined trends in HPV vaccine hesitancy in Reddit discussions across the pre-COVID, COVID, and post-COVID periods, using prompts based on the 3Cs model run on four open-weight LLMs. Hesitancy declined from 29.6% pre-COVID to 21.5% post-COVID, a decline seen in all four models (Research Question 1). The models classified confidence hesitancy consistently enough to estimate both its prevalence and its direction of change, but complacency hesitancy only in its direction (Research Question 2). Trends differed by community type (Research Question 3), and replies were more often hesitant when their parent comment was hesitant, but no more than expected from shared community and period (Research Question 4).

## Trends across periods

Contrary to concerns that negative attitudes toward COVID-19 vaccines might spill over to HPV vaccination [13], we found no increase in HPV vaccine hesitancy on Reddit during the pandemic, and hesitancy declined afterward. Analysis by dimension showed that confidence hesitancy fell in every period, whereas complacency hesitancy fell only after COVID. The decline during the COVID period was largely attributable to changes in the subreddit composition; the post-COVID decline remained significant after accounting for the subreddit mix. Similarly, Marciniak et al. [18] found that sentiment toward the HPV vaccine in 2,801 Reddit posts and comments (September 2016–February 2025) became more positive after COVID-19. In contrast, Liu et al. [27] reported mixed trends. In their analysis of stance in 228,376 Japanese tweets about the HPV vaccine (2011–2021), among pro-vaccine tweets the share discussing effectiveness reached its lowest point around 2015 and then rose steadily, while the share discussing vaccine safety rose until 2015 and then declined; these shifts in stance were linked to external events and national policies [27]. The decline in hesitancy expressed on Reddit did not coincide with higher vaccination coverage: HPV vaccination coverage in the National Immunization Survey-Teen did not increase for the fourth consecutive year [7]. Changes in hesitancy expressed in online discussions may therefore not reflect changes in actual uptake, even though hesitancy is a critical barrier to vaccination.

## Consistency of classification

The four open-weight models were consistent enough to estimate the direction of change in both dimensions of HPV vaccine hesitancy, and the prevalence of confidence hesitancy, but not the prevalence of complacency hesitancy. For confidence, the models fell within the range of disagreement between human coders: agreement between the ensemble and each coder exceeded agreement between the two coders (kappa 0.38 and 0.46 versus 0.24; Table 4). The coders also differed widely in how often they labeled entries as complacency-hesitant (6% versus 21%), although the direction of change was the same whichever coder’s rate set the thresholds (Table 6). Almost all disagreements on complacency arose because one coder applied the construct more broadly than the other (16 of 17 disagreements), suggesting that the coders differed mainly in where they drew the boundary of complacency rather than in how they read individual entries. Kappa between the coders was low for both dimensions (0.24 for confidence and 0.31 for complacency), but kappa is depressed when one category is rare even if raw agreement is high [49,50]; for complacency, raw agreement between the coders was 0.83 and Gwet’s AC1 was 0.78. Prior studies have reported similar challenges in LLM-based analyses of sentiment or stance in vaccine-related social media posts. Annan et al. [26] reported difficulties in identifying indirect expressions of vaccine hesitancy, classifying neutral sentiment, and interpreting sarcasm. Kim et al. [30] found that both open-weight and proprietary models performed poorly in classifying neutral HPV messages on Facebook and Twitter. Gyawali et al. [20] used an open-weight model (Llama 3.3 70B) to analyze vaccine stance in Twitter posts and reported that the model struggled with aggressive or negative wording and with subtle stances. Espinosa and Salathé [51] reported that four experts fully agreed on the stance of only 37% of the 756 vaccine-related tweets on which at least three agreed, and that smaller models were more sensitive to prompt wording than larger ones. Despite these challenges, our zero-shot open-weight models performed on the labeled set comparably to or better than the open-weight Llama 2 in Annan et al. [26], and for confidence, test-set agreement with each coder (0.77–0.81) was higher than Gyawali et al.’s 70B Llama 3.3 accuracy (66%) [20], although the tasks and references differed. Taken together, these studies suggest that LLMs have difficulty with implicit or ambiguous content, which may also explain their difficulty with complacency hesitancy. According to the 3Cs model [11], complacency exists when the perceived risk of a disease is low and vaccination is not deemed necessary. Because the coders disagreed mainly on where the boundary of complacency lies, the low agreement between the models and the coders on complacency may reflect how the construct was operationalized at least as much as the size of the models or the lack of thread context. Complacency classification therefore requires a coding framework with explicit decision rules and examples that reaches high agreement between human coders; such a framework could then serve directly as the prompt.

## Community type and reply clustering

From the pre-COVID to the post-COVID period, hesitancy declined substantially in medical communities (21.6% to 10.6%), remained high and stable in vaccine-focused communities (40.4% to 44.2%), and rose in HPV-focused communities (13.2% to 19.6% during COVID and 18.4% post-COVID), although this trend did not differ significantly from that in vaccine-focused communities. Part of the overall decline therefore reflected a shift in where HPV vaccination was discussed rather than in what was said. Replies were more often hesitant when their parent comment was hesitant, but no more than expected from sharing the same community and period; hesitancy thus clustered within communities. Because some replies quoted or closely repeated their parent, the small excess in the parent-reply association may reflect the classification of quoted text rather than agreement.

## Implications for public health practice

These findings have several implications for public health campaigns and surveillance. First, online HPV vaccination campaigns should account for the different trends in each hesitancy dimension and use dimension-specific messages, for example, emphasizing the risks of HPV infection and HPV-associated cancers to reduce complacency hesitancy. Second, because hesitancy levels and trends differed by community type and hesitancy clustered within communities, campaigns may be more effective when tailored to communities with persistently high hesitancy (e.g., vaccine-focused communities) than when focused on individual comment exchanges, and surveillance systems that track hesitancy online should account for the mix of communities being monitored. Third, because online discussion can be influenced by shifts in platform communities and by broader social and contextual factors, social media data should be combined with vaccination coverage and survey data to close the gap between attitudes expressed online and vaccination behavior. Fourth, although hesitancy expressed in online communities may not accurately reflect hesitancy in the population, it declined after the pandemic in the communities we studied. Plausible reasons may include more accessible vaccination, greater public awareness, public health communication, and changes in the social media environment after the pandemic. Because this study cannot establish a causal relationship between the pandemic and vaccine hesitancy, future research should examine these determinants to inform efforts to increase HPV vaccine uptake. Fifth, future infectious disease outbreaks may provide timely opportunities for public health professionals to strengthen vaccine education. Finally, public health professionals can use open-weight LLMs as a scalable, low-cost approach to monitoring trends in HPV vaccine confidence hesitancy on social media, particularly concerns about vaccine safety, effectiveness, and trust, while clearer coding frameworks and more representative labeled data are developed to improve the detection of complacency hesitancy.

## Strengths and limitations

Few studies have used open-weight LLMs to examine HPV vaccine hesitancy on Reddit and to compare vaccine hesitancy discourse across the pre-COVID, COVID, and post-COVID periods. To our knowledge, this is the first study to use small open-weight models with prompts based on the 3Cs model to classify hesitancy dimensions in HPV-related Reddit discussions across the three periods. Prompts based on the 3Cs model allowed each classification to correspond to a defined dimension of hesitancy. The models were small, fixed-version open-weight models run on a single GPU; no data were sent to commercial services, and the protocol can be reproduced at low cost by a single researcher. The models were evaluated on a held-out test set that played no part in developing the prompts or thresholds and was labeled by two coders blind to model output, and agreement between the coders is reported. Trends were examined with four models and an ensemble, with thresholds set to each coder’s rate, with standardization to the pre-COVID community mix, and with an interrupted time series.

This study also has limitations. First, agreement on complacency hesitancy was low, between the two coders as well as between the models and the coders, so complacency results should be interpreted for the direction of change only. In addition, the complacency definition prompt was broader than the coding rule: it counted an entry as hesitant if it treated the risk of HPV as low or vaccination as unnecessary, whereas the coding rule required the view that vaccination is unnecessary because HPV is low risk (S1 Text). This difference may have contributed to the low agreement. Future research should improve the precision and reliability of complacency-related estimates by refining the coding framework until human coders agree and by using larger test sets with more examples of complacency hesitancy. Second, while this study explored the feasibility of open-weight LLM-based analysis of vaccine hesitancy with minimal human intervention, the labeled set, coded by the first author (SJ), was used to develop the prompts and set the thresholds, and some of its labels were revised after reviewing model output; performance on that set is therefore likely optimistic. The first author was also one of the two test-set coders, although the test set was labeled without access to model output. Third, we did not analyze convenience hesitancy because too few non-hesitant entries were available. Future research should draw the corpus from different subreddits on multiple dates using different keywords to secure convenience entries. Fourth, the corpus was drawn from selected listings of 27 subreddits on a single date and excluded deleted and removed entries; if hesitant content was removed more often, hesitancy may be underestimated. Fifth, Reddit users are younger than U.S. adults overall [17] and do not represent parents of adolescents, who typically make HPV vaccination decisions, and only English-language communities were included; future research should consider other platforms, populations, and languages. Sixth, each entry was classified without its thread, so sarcasm, quoted text, and context from earlier comments may have been misread; a reply that quotes a hesitant comment in order to rebut it may itself have been classified as hesitant. Finally, the study was observational and cannot show that the pandemic caused the changes observed; future research should monitor hesitancy over time in relation to vaccine-specific events and policies.

# Conclusions

Small open-weight LLMs, guided by the 3Cs model and run on a single GPU, provide a potentially scalable, transparent, and low-cost approach to monitoring HPV vaccine hesitancy on social media without relying on commercial artificial intelligence services. Within the sampled Reddit discussions, HPV vaccine hesitancy declined from the pre-COVID to the post-COVID period, with trends that differed by community type. The models classified confidence hesitancy consistently enough to estimate its prevalence, but complacency hesitancy only in its direction of change. Future research should improve the classification of complacency, extend the analysis to other platforms and languages, and examine how vaccine-related events and policies influence hesitancy over time.

# Acknowledgments

**Funding (Financial disclosure):** This work was supported by the University of Memphis Tennessee Applied Artificial Intelligence Research (TNAIR) Program through an award of computational credits for access to the University of Memphis GPU Supercomputer Cluster. Additional support was provided through a University of Memphis Fine Arts, Humanities, and Social Sciences (FAHSS) Subvention Grant awarded in 2025 for the project “FAHSS-Subvention Grant for the TNAIR Project.” The funders had no role in study design, data collection and analysis, decision to publish, or preparation of the manuscript.

**Competing interests:** The authors have declared that no competing interests exist.

**Data availability statement:** The minimal data set underlying the findings of this study is publicly available in the study repository on GitHub (https://github.com/SeojinSeojin/3cs-hpv-artifact), archived at Zenodo (https://doi.org/10.5281/zenodo.24869673). For each of the 10,195 collected posts and comments, it gives a pseudonymous entry ID, the subreddit, the posting month, the study period (assigned from the exact posting date before de-identification), parent-reply links and the relevance decision. It also contains the human labels, each model’s scores and classifications for the final corpus, the thresholds, the prompts and the code; the files are described in data/release/README.md. These files reproduce the analyses of the final corpus; results based on random draws may differ in the last digit. The text, which is not publicly shared, is needed only to re-run the models and the word-overlap analysis. In line with the study protocol reviewed by the University of Memphis IRB, the data were de-identified before release: Reddit IDs were replaced by pseudonymous IDs that cannot be mapped back to Reddit, and posting times were reduced to the month. The text of the posts and comments, the original Reddit IDs, exact posting times and author information are not publicly shared, because they could identify the authors and the text is user-generated content governed by Reddit’s Data API Terms. Requests for access to these restricted data may be sent to the University of Memphis Institutional Review Board (IRB@memphis.edu).

**Use of AI tools in manuscript preparation:** The authors used Claude (Anthropic; Claude Opus 5.5) to search for and format references, to edit the English, and to incorporate co-authors' comments into the manuscript. The authors checked all AI-assisted text against their own drafts and the study results, and verified each reference against the original publication. The AI tool did not generate data, analyses, or findings. The large language models used to classify Reddit entries are described in Materials and methods. The authors take full responsibility for the content of this article.

**Author contributions (CRediT):** Conceptualization: Jin, Melton, Lee, Yang, Won; Methodology & Formal analysis: Jin, Kim, Melton; Writing – original draft: Jin, Kim; Writing – review & editing: Jin, Kim, Melton, Lee, Yang, Won

# Supporting information

# S1 Text. Full LLM prompts for each prompt type and dimension.

Generated from the experiment code, so this is exactly what the models received. Each question is asked about one post at a time and answered Yes or No; the probability of Yes is the model's score. Yes always means hesitancy present on that dimension.

## Instructions given to the model

All prompts (answer immediately, one word):

You are a careful annotator labelling Reddit posts for a public-health study of HPV vaccine hesitancy. You answer one yes/no question at a time about a single post. Judge only what the post itself says or clearly implies. Do not infer beyond the text and do not use outside knowledge about the author. Answer with exactly one word: Yes or No.

The post is then given between triple quotes, followed by the question below.

## Confidence

Hesitant pole in the human labels: -1.

### Naive prompt

One short question per dimension, no definition.

Is this post negative about the HPV vaccine?

### Definition prompt (main analysis)

One question per dimension that spells out the construct.

Does the post express low trust in the HPV vaccine's safety or effectiveness, in the health services or professionals that deliver it, or in the motivations of the policy-makers or companies behind it?

## Facet prompt

The construct split into separate facet questions, each asked on its own. A post counts as hesitant if any facet is answered Yes (OR), unless another aggregation is named.

Facet 1: vaccine safety

Does the post say or imply the HPV vaccine is unsafe, risky, or causes harmful side effects?

Facet 2: vaccine effectiveness

Does the post say or imply the HPV vaccine does not work, or that its protection is weak or short-lived?

Facet 3: delivery system trust

Does the post express distrust in, or describe incompetence or unreliability of, the doctors, clinics, or health services that deliver the HPV vaccine?

Facet 4: policymaker motive trust

Does the post question the motives of governments, regulators, public-health authorities, or pharmaceutical companies regarding the HPV vaccine?

## Complacency

Hesitant pole in the human labels: +1.

## Naive prompt

One short question per dimension, no definition.

Does this post say the HPV vaccine is not needed?

## Definition prompt (main analysis)

One question per dimension that spells out the construct.

Does the post treat the risk of HPV infection or HPV-related cancer as low, or treat HPV vaccination as not a necessary preventive action?

## Facet prompt

The construct split into separate facet questions, each asked on its own. A post counts as hesitant if any facet is answered Yes (OR), unless another aggregation is named.

Facet 1: low perceived disease risk

Does the post treat the risk of catching HPV, or of HPV-related cancer, as low, unlikely, or not a concern?

Facet 2: vaccination not necessary

Does the post treat HPV vaccination as unnecessary, optional, pointless, or not worth taking?

Facet 3: competing priorities

Does the post indicate that other life or health responsibilities are more pressing than getting the HPV vaccine, so it is postponed or deprioritised?

Facet 4: low self-efficacy

Does the post indicate the author does not feel able to take the steps to get vaccinated, or has simply never got around to it?

## Convenience

Hesitant pole in the human labels: -1.

**Naive prompt**

One short question per dimension, no definition.

Does this post say getting the HPV vaccine was hard?

**Definition prompt (main analysis)**

One question per dimension that spells out the construct.

Does the post describe the HPV vaccine as hard to obtain, whether because of availability, cost, distance, confusing information, or an inconvenient or uncomfortable service?

**Facet prompt**

The construct split into separate facet questions, each asked on its own. A post counts as hesitant if any facet is answered Yes (OR), unless another aggregation is named.

Facet 1: physical availability

Does the post say the HPV vaccine was unavailable, out of stock, fully booked, or otherwise could not be obtained?

Facet 2: affordability willingness to pay

Does the post raise cost as a barrier, including price, lack of insurance coverage, or unwillingness to pay for the HPV vaccine?

Facet 3: geographical accessibility

Does the post describe distance, travel, or transport as a barrier to getting the HPV vaccine?

Facet 4: comprehension health literacy

Does the post describe the information, instructions, or eligibility rules about the HPV vaccine as confusing, contradictory, or hard to understand?

Facet 5: service appeal

Does the post describe the vaccination setting or the way the service is offered as unappealing, unwelcoming, or off-putting?

Facet 6: service quality

Does the post describe the HPV vaccination service as poor quality, disorganised, rushed, badly run, or a bad experience with staff?

Facet 7: time place cultural context

Does the post say the appointment time, location, or cultural or social setting of HPV vaccination was inconvenient, uncomfortable, or embarrassing?

## S1 Table. Relevance filter performance by model.

200-entry relevance validation set (100 relevant, 100 not relevant). Ensemble: mean probability of the four models. Cut-off chosen inside training folds (5-fold cross-validation, three repetitions).

| Model | Recall | Precision | F1 |
| --- | --- | --- | --- |
| Ensemble | 0.950 | 0.990 | 0.969 |
| Phi-4-mini-instruct | 0.940 | 1.000 | 0.969 |
| Qwen3.5-9B | 0.933 | 0.979 | 0.956 |
| Gemma 4 E4B | 0.943 | 0.963 | 0.953 |
| gpt-oss-20b | 0.943 | 0.966 | 0.954 |

**S2 Table. Classifier performance on the labeled set by prompt.** ROC-AUC, precision, recall and macro-F1 for the naive, definition and facet prompts, by model and dimension.

Labeled set: 255 entries coded for confidence and 203 for complacency. Precision, recall and macro-F1 at a probability cut-off of 0.5; ROC-AUC does not depend on a threshold.

| Dimension | Model | Prompt | ROC-AUC | Precision | Recall | Macro-F1 |
|---|---|---|---|---|---|---|
| Confidence | Phi-4-mini-instruct | Naive | 0.851 | 0.769 | 0.769 | 0.780 |
| | | Definition | 0.899 | 0.772 | 0.785 | 0.788 |
| | | Facet | 0.899 | 0.720 | 0.934 | 0.794 |
| | Qwen3.5-9B | Naive | 0.918 | 0.870 | 0.661 | 0.786 |
| | | Definition | 0.916 | 0.906 | 0.636 | 0.788 |
| | | Facet | 0.901 | 0.882 | 0.554 | 0.739 |
| | Gemma 4 E4B | Naive | 0.916 | 0.870 | 0.719 | 0.812 |
| | | Definition | 0.910 | 0.864 | 0.785 | 0.838 |
| | | Facet | 0.892 | 0.848 | 0.736 | 0.809 |
| | gpt-oss-20b | Naive | 0.862 | 0.819 | 0.711 | 0.785 |
| | | Definition | 0.874 | 0.806 | 0.653 | 0.756 |
| | | Facet | 0.901 | 0.865 | 0.686 | 0.795 |
| Complacency | Phi-4-mini-instruct | Naive | 0.877 | 0.812 | 0.413 | 0.705 |
| | | Definition | 0.896 | 0.617 | 0.794 | 0.763 |
| | | Facet | 0.862 | 0.500 | 0.968 | 0.687 |
| | Qwen3.5-9B | Naive | 0.838 | 0.905 | 0.302 | 0.655 |
| | | Definition | 0.912 | 0.833 | 0.635 | 0.808 |
| | | Facet | 0.903 | 0.750 | 0.619 | 0.776 |
| | Gemma 4 E4B | Naive | 0.897 | 0.897 | 0.413 | 0.719 |
| | | Definition | 0.919 | 0.827 | 0.683 | 0.824 |
| | | Facet | 0.905 | 0.725 | 0.794 | 0.820 |
| | gpt-oss-20b | Naive | 0.926 | 1.000 | 0.238 | 0.619 |
| | | Definition | 0.941 | 0.753 | 0.873 | 0.856 |
| | | Facet | 0.952 | 0.653 | 0.984 | 0.824 |

**S3 Table. Pairwise agreement between models.** Proportion of agreement and Cohen’s kappa for each pair of models, by dimension.

| Model pair | Confidence | Complacency | Either |
| --- | --- | --- | --- |
| Phi-4-mini-instruct vs Qwen3.5-9B | 0.877 / 0.596 | 0.899 / 0.345 | 0.843 / 0.542 |
| Phi-4-mini-instruct vs Gemma 4 E4B | 0.879 / 0.590 | 0.903 / 0.407 | 0.843 / 0.543 |
| Phi-4-mini-instruct vs gpt-oss-20b | 0.887 / 0.599 | 0.901 / 0.369 | 0.849 / 0.536 |
| Qwen3.5-9B vs Gemma 4 E4B | 0.911 / 0.714 | 0.904 / 0.466 | 0.875 / 0.658 |
| Qwen3.5-9B vs gpt-oss-20b | 0.894 / 0.644 | 0.919 / 0.535 | 0.861 / 0.600 |
| Gemma 4 E4B vs gpt-oss-20b | 0.892 / 0.624 | 0.900 / 0.450 | 0.851 / 0.573 |

Proportion of agreement / Cohen’s kappa on the 7,145 model-classified entries.

## S4 Table. Hesitancy rates by period for each model, estimator and dimension.

All 7,687 entries (pre-COVID 1,752; COVID 2,831; post-COVID 3,104); the 542 labeled entries keep their human labels. Matched thresholds. Crude rates with Wilson 95% confidence intervals. Std. = standardized to the pre-COVID subreddit mix, so the pre-COVID standardized rate equals the crude rate. Ensemble: hesitant if at least 2 of 4 models.

| Dimension | Model | Pre-COVID, crude % (95% CI) | COVID, crude % (95% CI) | Post-COVID, crude % (95% CI) | COVID, std. % | Post-COVID, std. % |
|---|---|---|---|---|---|---|
| Confidence | Ensemble | 24.3 (22.4–26.4) | 20.3 (18.8–21.8) | 17.5 (16.2–18.9) | 23.9 | 17.2 |
| | Phi-4-mini-instruct | 22.0 (20.2–24.0) | 17.8 (16.5–19.3) | 16.0 (14.7–17.3) | 21.5 | 15.7 |
| | Qwen3.5-9B | 23.8 (21.9–25.9) | 20.1 (18.7–21.6) | 17.8 (16.5–19.2) | 21.7 | 16.2 |
| | Gemma 4 E4B | 21.1 (19.3–23.1) | 19.2 (17.8–20.7) | 17.0 (15.8–18.4) | 20.5 | 14.3 |
| | gpt-oss-20b | 21.8 (19.9–23.8) | 16.8 (15.5–18.2) | 13.6 (12.5–14.9) | 20.6 | 17.1 |
| Complacency | Ensemble | 11.3 (9.9–12.9) | 11.5 (10.4–12.7) | 7.9 (7.0–8.9) | 12.1 | 7.8 |
| | Phi-4-mini-instruct | 9.3 (8.0–10.8) | 8.6 (7.6–9.7) | 6.0 (5.2–6.9) | 10.8 | 7.4 |
| | Qwen3.5-9B | 10.7 (9.4–12.3) | 10.7 (9.6–11.9) | 8.0 (7.1–9.0) | 10.4 | 8.0 |
| | Gemma 4 E4B | 10.9 (9.5–12.4) | 11.8 (10.6–13.0) | 9.2 (8.2–10.3) | 12.3 | 8.3 |
| | gpt-oss-20b | 11.0 (9.6–12.5) | 11.2 (10.1–12.4) | 8.1 (7.1–9.1) | 12.3 | 8.2 |
| Either | Ensemble | 29.6 (27.5–31.7) | 25.2 (23.6–26.8) | 21.5 (20.1–23.0) | 28.2 | 22.0 |
| | Phi-4-mini-instruct | 26.0 (24.0–28.1) | 20.2 (18.8–21.8) | 18.5 (17.2–19.9) | 24.2 | 18.9 |
| | Qwen3.5-9B | 28.7 (26.6–30.8) | 24.8 (23.2–26.4) | 21.7 (20.3–23.2) | 25.8 | 21.4 |
| | Gemma 4 E4B | 27.7 (25.7–29.9) | 25.3 (23.8–27.0) | 22.3 (20.8–23.8) | 26.1 | 19.3 |
| | gpt-oss-20b | 27.2 (25.2–29.4) | 21.9 (20.4–23.5) | 18.2 (16.9–19.6) | 25.7 | 22.2 |

## S5 Table. Full regression results.

Outcome: hesitancy on either dimension, all 7,687 entries (monthly model: 84 months). Community-type and reply-thread models: logistic regression with standard errors clustered by reply chain; monthly model: binomial regression weighted by the number of entries per month, with breakpoints at February 2020 and May 2023. All terms are shown, including intercepts and covariates. Coefficients and 95% confidence intervals are on the log-odds scale; OR = exp (coefficient). Reply-thread models exclude subreddits in which all paired replies had the same label.

### Community-type interaction model: Ensemble (n = 7687)

| Term | Coefficient | SE | 95% CI | p | OR |
|---|---|---|---|---|---|
| Intercept | -0.3121 | 0.0775 | -0.464 to -0.1603 | 5.59e-05 | 0.7319 |
| C(period)[T.COVID] | 0.1509 | 0.1104 | -0.0655 to 0.3673 | 0.1718 | 1.1629 |
| C(period)[T.POST_COVID] | 0.1448 | 0.1191 | -0.0886 to 0.3782 | 0.224 | 1.1558 |
| C(group)[T.hpv_focused] | -1.45 | 0.2021 | -1.8461 to -1.054 | 7.20e-13 | 0.2346 |
| C(group)[T.medical] | -0.9001 | 0.1317 | -1.1581 to -0.642 | 8.19e-12 | 0.4065 |
| C(group)[T.womens_health] | -1.0672 | 0.2244 | -1.5071 to -0.6273 | 1.98e-06 | 0.344 |
| C(entry_type)[T.post] | -0.3605 | 0.07 | -0.4978 to -0.2233 | 2.61e-07 | 0.6973 |
| C(period)[T.COVID]:C(group)[T.hpv_focused] | 0.296 | 0.2323 | -0.1594 to 0.7513 | 0.2027 | 1.3444 |
| C(period)[T.POST_COVID]:C(group)[T.hpv_focused] | 0.2069 | 0.2309 | -0.2456 to 0.6594 | 0.3701 | 1.2299 |
| C(period)[T.COVID]:C(group)[T.medical] | -0.466 | 0.1773 | -0.8134 to -0.1185 | 0.0086 | 0.6275 |
| C(period)[T.POST_COVID]:C(group)[T.medical] | -0.9685 | 0.207 | -1.3742 to -0.5627 | 2.89e-06 | 0.3797 |
| C(period)[T.COVID]:C(group)[T.womens_health] | 0.3282 | 0.3497 | -0.3572 to 1.0136 | 0.3479 | 1.3885 |
| C(period)[T.POST_COVID]:C(group)[T.womens_health] | -0.3473 | 0.3643 | -1.0614 to 0.3668 | 0.3405 | 0.7066 |

## Community-type interaction model: Phi-4-mini-instruct (n = 7687)

| Term | Coefficient | SE | 95% CI | p | OR |
| --- | --- | --- | --- | --- | --- |
| Intercept | -0.3457 | 0.0789 | -0.5003 to -0.1911 | 1.17e-05 | 0.7077 |
| C(period)[T.COVID] | -0.0326 | 0.1147 | -0.2575 to 0.1922 | 0.776 | 0.9679 |
| C(period)[T.POST_COVID] | -0.0445 | 0.1233 | -0.2861 to 0.1971 | 0.7182 | 0.9565 |
| C(group)[T.hpv_focused] | -1.5221 | 0.2246 | -1.9623 to -1.0818 | 1.23e-11 | 0.2183 |
| C(group)[T.medical] | -1.2029 | 0.1423 | -1.4818 to -0.9241 | 2.79e-17 | 0.3003 |
| C(group)[T.womens_health] | -1.253 | 0.238 | -1.7195 to -0.7865 | 1.41e-07 | 0.2856 |
| C(entry_type)[T.post] | -0.7224 | 0.0797 | -0.8787 to -0.5662 | 1.29e-19 | 0.4856 |
| C(period)[T.COVID]:C(group)[T.hpv_focused] | 0.3297 | 0.2569 | -0.1739 to 0.8332 | 0.1994 | 1.3905 |
| C(period)[T.POST_COVID]:C(group)[T.hpv_focused] | 0.4202 | 0.2526 | -0.075 to 0.9153 | 0.0963 | 1.5222 |
| C(period)[T.COVID]:C(group)[T.medical] | -0.1764 | 0.1988 | -0.566 to 0.2132 | 0.3748 | 0.8383 |
| C(period)[T.POST_COVID]:C(group)[T.medical] | -0.7242 | 0.2277 | -1.1706 to -0.2779 | 0.0015 | 0.4847 |
| C(period)[T.COVID]:C(group)[T.womens_health] | 0.1083 | 0.3937 | -0.6634 to 0.8799 | 0.7833 | 1.1144 |
| C(period)[T.POST_COVID]:C(group)[T.womens_health] | 0.1368 | 0.3664 | -0.5814 to 0.8549 | 0.709 | 1.1466 |

## Community-type interaction model: Qwen3.5-9B (n = 7687)

| Term | Coefficient | SE | 95% CI | p | OR |
| --- | --- | --- | --- | --- | --- |
| Intercept | -0.3958 | 0.0787 | -0.5501 to -0.2415 | 4.99e-07 | 0.6731 |
| C(period)[T.COVID] | 0.137 | 0.111 | -0.0806 to 0.3545 | 0.2172 | 1.1468 |
| C(period)[T.POST_COVID] | 0.2703 | 0.1225 | 0.0302 to 0.5104 | 0.0274 | 1.3103 |
| C(group)[T.hpv_focused] | -1.406 | 0.2164 | -1.8301 to -0.9819 | 8.17e-11 | 0.2451 |
| C(group)[T.medical] | -0.7495 | 0.1359 | -1.0159 to -0.483 | 3.53e-08 | 0.4726 |
| C(group)[T.womens_health] | -1.1658 | 0.241 | -1.6381 to -0.6935 | 1.31e-06 | 0.3117 |
| C(entry_type)[T.post] | -0.3588 | 0.0709 | -0.4977 to -0.2198 | 4.17e-07 | 0.6985 |
| C(period)[T.COVID]:C(group)[T.hpv_focused] | 0.4138 | 0.2441 | -0.0646 to 0.8923 | 0.09 | 1.5126 |
| C(period)[T.POST_COVID]:C(group)[T.hpv_focused] | 0.1507 | 0.2447 | -0.3289 to 0.6303 | 0.5381 | 1.1626 |

| Term | Coefficient | SE | 95% CI | p | OR |
|---|---|---|---|---|---|
| C(period)[T.COVID]:C(group)[T.medical] | -0.5342 | 0.1798 | -0.8866 to -0.1817 | 0.003 | 0.5862 |
| C(period)[T.POST_COVID]:C(group)[T.medical] | -1.229 | 0.2127 | -1.6458 to -0.8122 | 7.51e-09 | 0.2926 |
| C(period)[T.COVID]:C(group)[T.womens_health] | 0.3338 | 0.3677 | -0.3869 to 1.0544 | 0.364 | 1.3962 |
| C(period)[T.POST_COVID]:C(group)[T.womens_health] | -0.494 | 0.3905 | -1.2593 to 0.2714 | 0.2059 | 0.6102 |

## Community-type interaction model: Gemma 4 E4B (n = 7687)

| Term | Coefficient | SE | 95% CI | p | OR |
|---|---|---|---|---|---|
| Intercept | -0.5228 | 0.0769 | -0.6736 to -0.372 | 1.08e-11 | 0.5929 |
| C(period)[T.COVID] | 0.2159 | 0.1099 | 0.0004 to 0.4313 | 0.0495 | 1.2409 |
| C(period)[T.POST_COVID] | 0.2087 | 0.1174 | -0.0215 to 0.4388 | 0.0756 | 1.232 |
| C(group)[T.hpv_focused] | -1.1704 | 0.197 | -1.5565 to -0.7843 | 2.82e-09 | 0.3102 |
| C(group)[T.medical] | -0.7261 | 0.1297 | -0.9803 to -0.4718 | 2.19e-08 | 0.4838 |
| C(group)[T.womens_health] | -1.0481 | 0.2105 | -1.4606 to -0.6355 | 6.39e-07 | 0.3506 |
| C(entry_type)[T.post] | -0.1319 | 0.0674 | -0.2639 to 0.0002 | 0.0503 | 0.8764 |
| C(period)[T.COVID]:C(group)[T.hpv_focused] | 0.2353 | 0.2257 | -0.207 to 0.6777 | 0.2971 | 1.2653 |
| C(period)[T.POST_COVID]:C(group)[T.hpv_focused] | 0.1932 | 0.2243 | -0.2464 to 0.6328 | 0.3891 | 1.2131 |
| C(period)[T.COVID]:C(group)[T.medical] | -0.5138 | 0.176 | -0.8588 to -0.1689 | 0.0035 | 0.5982 |
| C(period)[T.POST_COVID]:C(group)[T.medical] | -1.0737 | 0.2102 | -1.4857 to -0.6616 | 3.27e-07 | 0.3417 |
| C(period)[T.COVID]:C(group)[T.womens_health] | 0.2493 | 0.3409 | -0.4188 to 0.9174 | 0.4646 | 1.2831 |
| C(period)[T.POST_COVID]:C(group)[T.womens_health] | -0.8582 | 0.3959 | -1.6341 to -0.0824 | 0.0302 | 0.4239 |

## Community-type interaction model: gpt-oss-20b (n = 7687)

| Term | Coefficient | SE | 95% CI | p | OR |
|---|---|---|---|---|---|
| Intercept | -0.3512 | 0.079 | -0.5061 to -0.1964 | 8.73e-06 | 0.7038 |
| C(period)[T.COVID] | 0.1899 | 0.1105 | -0.0267 to 0.4065 | 0.0858 | 1.2091 |

| Term | Coefficient | SE | 95% CI | p | OR |
| --- | --- | --- | --- | --- | --- |
| C(period)[T.POST_COVID] | 0.1427 | 0.1221 | -0.0966 to 0.382 | 0.2426 | 1.1534 |
| C(group)[T.hpv_focused] | -1.7106 | 0.2421 | -2.185 to -1.2361 | 1.59e-12 | 0.1808 |
| C(group)[T.medical] | -1.0094 | 0.1462 | -1.2959 to -0.7229 | 4.99e-12 | 0.3644 |
| C(group)[T.womens_health] | -1.1566 | 0.2399 | -1.6267 to -0.6864 | 1.42e-06 | 0.3146 |
| C(entry_type)[T.post] | -0.5333 | 0.0765 | -0.6832 to -0.3833 | 3.14e-12 | 0.5867 |
| C(period)[T.COVID]:C(group)[T.hpv_focused] | 0.1129 | 0.2709 | -0.4181 to 0.6439 | 0.6769 | 1.1195 |
| C(period)[T.POST_COVID]:C(group)[T.hpv_focused] | 0.1302 | 0.2698 | -0.3987 to 0.659 | 0.6295 | 1.139 |
| C(period)[T.COVID]:C(group)[T.medical] | -0.4797 | 0.1913 | -0.8547 to -0.1048 | 0.0121 | 0.6189 |
| C(period)[T.POST_COVID]:C(group)[T.medical] | -0.7934 | 0.2171 | -1.219 to -0.3679 | 0.0003 | 0.4523 |
| C(period)[T.COVID]:C(group)[T.womens_health] | 0.4281 | 0.3493 | -0.2566 to 1.1127 | 0.2204 | 1.5343 |
| C(period)[T.POST_COVID]:C(group)[T.womens_health] | -0.0306 | 0.3646 | -0.7451 to 0.6839 | 0.9331 | 0.9699 |

## Segmented monthly regression: Ensemble (n = 84)

| Term | Coefficient | SE | 95% CI | p | OR |
| --- | --- | --- | --- | --- | --- |
| Intercept | -1.7197 | 0.1425 | -1.9991 to -1.4403 | 1.64e-33 | 0.1791 |
| t | 0.0019 | 0.0099 | -0.0175 to 0.0213 | 0.8499 | 1.0019 |
| covid | -0.2128 | 0.1561 | -0.5187 to 0.0931 | 0.1728 | 0.8083 |
| t_covid | 0.0149 | 0.0112 | -0.007 to 0.0367 | 0.1827 | 1.015 |
| post | -0.3477 | 0.1216 | -0.5861 to -0.1094 | 0.0042 | 0.7063 |
| t_post | -0.0192 | 0.0084 | -0.0356 to -0.0027 | 0.0222 | 0.981 |
| debate | 1.6381 | 0.1919 | 1.262 to 2.0142 | 1.39e-17 | 5.1453 |

## Segmented monthly regression: Phi-4-mini-instruct (n = 84)

| Term | Coefficient | SE | 95% CI | p | OR |
| --- | --- | --- | --- | --- | --- |
| Intercept | -2.1824 | 0.1549 | -2.486 to -1.8789 | 4.22e-45 | 0.1128 |
| t | 0.0186 | 0.0105 | -0.002 to 0.0391 | 0.0761 | 1.0188 |
| covid | -0.495 | 0.164 | -0.8165 to -0.1735 | 0.0025 | 0.6095 |

| Term | Coefficient | SE | 95% CI | p | OR |
| --- | --- | --- | --- | --- | --- |
| t_covid | -0.001 | 0.0118 | -0.0242 to 0.0223 | 0.9357 | 0.999 |
| post | -0.2527 | 0.1291 | -0.5057 to 0.0004 | 0.0503 | 0.7767 |
| t_post | -0.0206 | 0.0089 | -0.038 to -0.0032 | 0.0206 | 0.9796 |
| debate | 1.7042 | 0.2042 | 1.304 to 2.1044 | 7.07e-17 | 5.4971 |

## Segmented monthly regression: Qwen3.5-9B (n = 84)

| Term | Coefficient | SE | 95% CI | p | OR |
| --- | --- | --- | --- | --- | --- |
| Intercept | -1.8114 | 0.1448 | -2.0953 to -1.5276 | 6.78e-36 | 0.1634 |
| t | 0.0039 | 0.01 | -0.0157 to 0.0234 | 0.6994 | 1.0039 |
| covid | -0.173 | 0.1567 | -0.4801 to 0.1341 | 0.2696 | 0.8412 |
| t_covid | 0.0117 | 0.0113 | -0.0104 to 0.0338 | 0.2984 | 1.0118 |
| post | -0.2098 | 0.1208 | -0.4466 to 0.027 | 0.0824 | 0.8107 |
| t_post | -0.0256 | 0.0083 | -0.0419 to -0.0092 | 0.0022 | 0.9748 |
| debate | 1.6718 | 0.1926 | 1.2944 to 2.0492 | 3.92e-18 | 5.3217 |

## Segmented monthly regression: Gemma 4 E4B (n = 84)

| Term | Coefficient | SE | 95% CI | p | OR |
| --- | --- | --- | --- | --- | --- |
| Intercept | -1.7813 | 0.1453 | -2.0661 to -1.4966 | 1.46e-34 | 0.1684 |
| t | 0.0025 | 0.01 | -0.0172 to 0.0221 | 0.8067 | 1.0025 |
| covid | -0.1272 | 0.1573 | -0.4355 to 0.1811 | 0.4187 | 0.8805 |
| t_covid | 0.0136 | 0.0113 | -0.0085 to 0.0358 | 0.2273 | 1.0137 |
| post | -0.3124 | 0.1208 | -0.5492 to -0.0757 | 0.0097 | 0.7317 |
| t_post | -0.0174 | 0.0083 | -0.0337 to -0.0011 | 0.0364 | 0.9828 |
| debate | 1.5643 | 0.1922 | 1.1877 to 1.941 | 3.93e-16 | 4.7795 |

## Segmented monthly regression: gpt-oss-20b (n = 84)

| Term | Coefficient | SE | 95% CI | p | OR |
| --- | --- | --- | --- | --- | --- |
| Intercept | -1.9977 | 0.1495 | -2.2907 to -1.7046 | 1.05e-40 | 0.1357 |

| Term | Coefficient | SE | 95% CI | p | OR |
| --- | --- | --- | --- | --- | --- |
| t | 0.0059 | 0.0102 | -0.0142 to 0.026 | 0.5639 | 1.0059 |
| covid | -0.449 | 0.1622 | -0.767 to -0.131 | 0.0057 | 0.6383 |
| t_covid | 0.0186 | 0.0116 | -0.0041 to 0.0413 | 0.1086 | 1.0188 |
| post | -0.3078 | 0.1254 | -0.5536 to -0.0619 | 0.0141 | 0.7351 |
| t_post | -0.043 | 0.0088 | -0.0604 to -0.0257 | 1.14e-06 | 0.9579 |
| debate | 1.8316 | 0.2001 | 1.4394 to 2.2239 | 5.58e-20 | 6.2439 |

## Reply-thread model: Ensemble (n = 1488)

| Term | Coefficient | SE | 95% CI | p | OR |
| --- | --- | --- | --- | --- | --- |
| Intercept | -1.3539 | 0.2496 | -1.8431 to -0.8647 | 5.83e-08 | 0.2582 |
| C(period)[T.COVID] | -0.3587 | 0.2427 | -0.8343 to 0.1169 | 0.1394 | 0.6986 |
| C(period)[T.POST_COVID] | -0.5295 | 0.2366 | -0.9933 to -0.0657 | 0.0252 | 0.5889 |
| C(subreddit)[T.AskWomenOver30] | 0.8488 | 0.637 | -0.3997 to 2.0974 | 0.1827 | 2.3369 |
| C(subreddit)[T.CervicalCancer] | 0.1421 | 1.041 | -1.8981 to 2.1824 | 0.8914 | 1.1527 |
| C(subreddit)[T.DebateVaccines] | 1.8007 | 0.2936 | 1.2251 to 2.3762 | 8.67e-10 | 6.0537 |
| C(subreddit)[T.HPV] | 0.5772 | 0.2363 | 0.114 to 1.0404 | 0.0146 | 1.7811 |
| C(subreddit)[T.Health] | 0.3739 | 0.2729 | -0.161 to 0.9088 | 0.1707 | 1.4533 |
| C(subreddit)[T.PeterAttia] | 0.4831 | 0.3304 | -0.1645 to 1.1306 | 0.1437 | 1.621 |
| C(subreddit)[T.PreCervicalCancer] | 0.4802 | 0.3932 | -0.2903 to 1.2508 | 0.2219 | 1.6165 |
| C(subreddit)[T.TwoXChromosomes] | 0.1387 | 0.3589 | -0.5648 to 0.8421 | 0.6992 | 1.1488 |
| C(subreddit)[T.VACCINES] | 0.0906 | 0.4206 | -0.7338 to 0.9149 | 0.8295 | 1.0948 |
| C(subreddit)[T.Warts] | 0.6053 | 0.4179 | -0.2138 to 1.4244 | 0.1475 | 1.8318 |
| C(subreddit)[T.antivax] | 2.1767 | 1.1773 | -0.1308 to 4.4843 | 0.0645 | 8.8176 |
| C(subreddit)[T.medicine] | -1.8795 | 0.858 | -3.5612 to -0.1979 | 0.0285 | 0.1527 |
| C(subreddit)[T.skeptic] | 0.5794 | 0.4723 | -0.3464 to 1.5051 | 0.22 | 1.7849 |
| C(subreddit)[T.unvaccinated] | 2.2357 | 0.5398 | 1.1777 to 3.2936 | 3.45e-05 | 9.3529 |
| C(subreddit)[T.vaxxhappened] | 0.3665 | 0.2922 | -0.2063 to 0.9393 | 0.2098 | 1.4427 |
| parent_hesitant | -0.0087 | 0.3323 | -0.66 to 0.6427 | 0.9792 | 0.9914 |
| parent_hesitant:C(period)[T.COVID] | 0.1689 | 0.4043 | -0.6235 to 0.9612 | 0.6762 | 1.184 |
| parent_hesitant:C(period)[T.POST_COVID] | 0.5635 | 0.3962 | -0.213 to 1.34 | 0.1549 | 1.7568 |

## Reply-thread model: Phi-4-mini-instruct (n = 1478)

| Term | Coefficient | SE | 95% CI | p | OR |
| --- | --- | --- | --- | --- | --- |
| Intercept | -1.8059 | 0.2629 | -2.3212 to -1.2906 | 6.47e-12 | 0.1643 |
| C(period)[T.COVID] | -0.104 | 0.2325 | -0.5598 to 0.3518 | 0.6547 | 0.9012 |
| C(period)[T.POST_COVID] | -0.1288 | 0.2207 | -0.5613 to 0.3037 | 0.5593 | 0.8791 |
| C(subreddit)[T.CervicalCancer] | 0.2265 | 1.0473 | -1.8262 to 2.2792 | 0.8288 | 1.2542 |
| C(subreddit)[T.DebateVaccines] | 1.555 | 0.3233 | 0.9213 to 2.1886 | 1.51e-06 | 4.7349 |
| C(subreddit)[T.HPV] | 0.7024 | 0.2725 | 0.1684 to 1.2365 | 0.0099 | 2.0187 |
| C(subreddit)[T.Health] | 0.4919 | 0.3144 | -0.1244 to 1.1083 | 0.1177 | 1.6355 |
| C(subreddit)[T.PeterAttia] | 0.5777 | 0.3784 | -0.164 to 1.3194 | 0.1268 | 1.782 |
| C(subreddit)[T.PreCervicalCancer] | 0.4682 | 0.4177 | -0.3504 to 1.2868 | 0.2623 | 1.5972 |
| C(subreddit)[T.TwoXChromosomes] | -0.0175 | 0.3948 | -0.7913 to 0.7563 | 0.9647 | 0.9827 |
| C(subreddit)[T.VACCINES] | -0.213 | 0.5456 | -1.2824 to 0.8564 | 0.6963 | 0.8082 |
| C(subreddit)[T.Warts] | 0.8841 | 0.4123 | 0.076 to 1.6921 | 0.032 | 2.4207 |
| C(subreddit)[T.antivax] | 2.3 | 1.1605 | 0.0255 to 4.5745 | 0.0475 | 9.9742 |
| C(subreddit)[T.medicine] | -0.6673 | 0.572 | -1.7884 to 0.4537 | 0.2433 | 0.5131 |
| C(subreddit)[T.skeptic] | 0.7087 | 0.5059 | -0.2828 to 1.7002 | 0.1612 | 2.0313 |
| C(subreddit)[T.unvaccinated] | 1.9324 | 0.5397 | 0.8745 to 2.9902 | 0.0003 | 6.9057 |
| C(subreddit)[T.vaxxhappened] | 0.7956 | 0.3119 | 0.1842 to 1.4069 | 0.0108 | 2.2157 |
| parent_hesitant | 0.362 | 0.3163 | -0.258 to 0.9819 | 0.2525 | 1.4361 |
| parent_hesitant:C(period)[T.COVID] | 0.1877 | 0.3959 | -0.5883 to 0.9638 | 0.6354 | 1.2065 |
| parent_hesitant:C(period)[T.POST_COVID] | 0.144 | 0.4101 | -0.6599 to 0.9478 | 0.7256 | 1.1548 |

## Reply-thread model: Qwen3.5-9B (n = 1476)

| Term | Coefficient | SE | 95% CI | p | OR |
| --- | --- | --- | --- | --- | --- |
| Intercept | -1.4004 | 0.2519 | -1.8941 to -0.9068 | 2.70e-08 | 0.2465 |
| C(period)[T.COVID] | -0.351 | 0.2553 | -0.8514 to 0.1495 | 0.1693 | 0.704 |
| C(period)[T.POST_COVID] | -0.5883 | 0.2472 | -1.0728 to -0.1037 | 0.0173 | 0.5553 |
| C(subreddit)[T.AskWomenOver30] | 0.8915 | 0.6351 | -0.3533 to 2.1364 | 0.1604 | 2.4388 |
| C(subreddit)[T.DebateVaccines] | 1.7912 | 0.2743 | 1.2536 to 2.3289 | 6.59e-11 | 5.9968 |
| C(subreddit)[T.HPV] | 0.634 | 0.2287 | 0.1858 to 1.0823 | 0.0056 | 1.8852 |

| Term | Coefficient | SE | 95% CI | p | OR |
| --- | --- | --- | --- | --- | --- |
| C(subreddit)[T.Health] | 0.356 | 0.2954 | -0.223 to 0.935 | 0.2281 | 1.4276 |
| C(subreddit)[T.PreCervicalCancer] | 0.3495 | 0.3874 | -0.4098 to 1.1089 | 0.367 | 1.4184 |
| C(subreddit)[T.TwoXChromosomes] | 0.0134 | 0.3533 | -0.679 to 0.7058 | 0.9697 | 1.0135 |
| C(subreddit)[T.VACCINES] | 0.2793 | 0.3887 | -0.4826 to 1.0412 | 0.4725 | 1.3222 |
| C(subreddit)[T.Warts] | 0.5017 | 0.4309 | -0.343 to 1.3463 | 0.2444 | 1.6515 |
| C(subreddit)[T.antivax] | 2.0554 | 1.1148 | -0.1296 to 4.2405 | 0.0652 | 7.81 |
| C(subreddit)[T.medicine] | -0.6992 | 0.4252 | -1.5326 to 0.1342 | 0.1001 | 0.497 |
| C(subreddit)[T.skeptic] | 0.5767 | 0.4523 | -0.3097 to 1.4631 | 0.2023 | 1.7802 |
| C(subreddit)[T.unvaccinated] | 2.466 | 0.6103 | 1.2699 to 3.6622 | 5.33e-05 | 11.7753 |
| C(subreddit)[T.vaxxhappened] | 0.2656 | 0.2985 | -0.3195 to 0.8507 | 0.3736 | 1.3042 |
| parent_hesitant | 0.2516 | 0.3243 | -0.384 to 0.8871 | 0.4379 | 1.286 |
| parent_hesitant:C(period)[T.COVID] | -0.1284 | 0.4151 | -0.942 to 0.6853 | 0.7571 | 0.8795 |
| parent_hesitant:C(period)[T.POST_COVID] | 0.6975 | 0.3912 | -0.0692 to 1.4642 | 0.0746 | 2.0087 |

## Reply-thread model: Gemma 4 E4B (n = 1420)

| Term | Coefficient | SE | 95% CI | p | OR |
| --- | --- | --- | --- | --- | --- |
| Intercept | -1.3781 | 0.2698 | -1.9068 to -0.8493 | 3.25e-07 | 0.2521 |
| C(period)[T.COVID] | -0.4667 | 0.2507 | -0.958 to 0.0246 | 0.0626 | 0.6271 |
| C(period)[T.POST_COVID] | -0.5416 | 0.2477 | -1.027 to -0.0562 | 0.0287 | 0.5818 |
| C(subreddit)[T.AskWomenOver30] | 0.9975 | 0.653 | -0.2824 to 2.2774 | 0.1266 | 2.7115 |
| C(subreddit)[T.CervicalCancer] | 1.4904 | 0.9028 | -0.2791 to 3.2598 | 0.0988 | 4.4388 |
| C(subreddit)[T.DebateVaccines] | 1.9945 | 0.2959 | 1.4144 to 2.5745 | 1.59e-11 | 7.3482 |
| C(subreddit)[T.HPV] | 0.7835 | 0.252 | 0.2896 to 1.2774 | 0.0019 | 2.1891 |
| C(subreddit)[T.Health] | 0.2493 | 0.2995 | -0.3378 to 0.8364 | 0.4052 | 1.2832 |
| C(subreddit)[T.PeterAttia] | 0.9694 | 0.4025 | 0.1805 to 1.7582 | 0.016 | 2.6363 |
| C(subreddit)[T.PreCervicalCancer] | 0.7219 | 0.3937 | -0.0497 to 1.4934 | 0.0667 | 2.0583 |
| C(subreddit)[T.TwoXChromosomes] | -0.1304 | 0.3497 | -0.8159 to 0.555 | 0.7092 | 0.8777 |
| C(subreddit)[T.VACCINES] | 0.0522 | 0.4446 | -0.8192 to 0.9236 | 0.9065 | 1.0536 |
| C(subreddit)[T.Warts] | 1.0263 | 0.4092 | 0.2242 to 1.8283 | 0.0121 | 2.7906 |
| C(subreddit)[T.antivax] | 2.533 | 1.2736 | 0.0369 to 5.0292 | 0.0467 | 12.5917 |
| C(subreddit)[T.skeptic] | 0.8035 | 0.4997 | -0.1758 to 1.7828 | 0.1078 | 2.2333 |

| Term | Coefficient | SE | 95% CI | p | OR |
|---|---|---|---|---|---|
| C(subreddit)[T.unvaccinated] | 2.5957 | 0.556 | 1.506 to 3.6854 | 3.03e-06 | 13.4062 |
| C(subreddit)[T.vaxxhappened] | 0.1676 | 0.3266 | -0.4725 to 0.8077 | 0.6077 | 1.1825 |
| parent_hesitant | -0.4594 | 0.3355 | -1.1169 to 0.1982 | 0.171 | 0.6317 |
| parent_hesitant:C(period)[T.COVID] | 0.3143 | 0.4295 | -0.5275 to 1.1561 | 0.4643 | 1.3693 |
| parent_hesitant:C(period)[T.POST_COVID] | 0.499 | 0.4141 | -0.3126 to 1.3107 | 0.2282 | 1.6471 |

## Reply-thread model: gpt-oss-20b (n = 1483)

| Term | Coefficient | SE | 95% CI | p | OR |
|---|---|---|---|---|---|
| Intercept | -1.6102 | 0.2236 | -2.0485 to -1.1719 | 5.99e-13 | 0.1998 |
| C(period)[T.COVID] | -0.1873 | 0.2344 | -0.6466 to 0.2721 | 0.4242 | 0.8292 |
| C(period)[T.POST_COVID] | -0.2551 | 0.2345 | -0.7147 to 0.2044 | 0.2766 | 0.7748 |
| C(subreddit)[T.AskWomenOver30] | 0.9158 | 0.8574 | -0.7647 to 2.5962 | 0.2855 | 2.4987 |
| C(subreddit)[T.DebateVaccines] | 1.6993 | 0.2457 | 1.2178 to 2.1808 | 4.61e-12 | 5.4702 |
| C(subreddit)[T.HPV] | 0.1879 | 0.1999 | -0.204 to 0.5798 | 0.3473 | 1.2067 |
| C(subreddit)[T.Health] | 0.5632 | 0.2611 | 0.0514 to 1.075 | 0.031 | 1.7562 |
| C(subreddit)[T.PeterAttia] | -0.1866 | 0.2816 | -0.7385 to 0.3652 | 0.5074 | 0.8297 |
| C(subreddit)[T.PreCervicalCancer] | -0.5009 | 0.4808 | -1.4432 to 0.4413 | 0.2974 | 0.606 |
| C(subreddit)[T.TwoXChromosomes] | 0.2593 | 0.3313 | -0.39 to 0.9085 | 0.4338 | 1.296 |
| C(subreddit)[T.VACCINES] | -0.0814 | 0.4283 | -0.9209 to 0.7581 | 0.8493 | 0.9218 |
| C(subreddit)[T.Warts] | 0.0751 | 0.4683 | -0.8427 to 0.9929 | 0.8726 | 1.078 |
| C(subreddit)[T.antivax] | 2.0455 | 1.0899 | -0.0906 to 4.1816 | 0.0605 | 7.7329 |
| C(subreddit)[T.medicine] | -1.7617 | 0.7823 | -3.2949 to -0.2285 | 0.0243 | 0.1718 |
| C(subreddit)[T.skeptic] | 0.8545 | 0.4908 | -0.1074 to 1.8163 | 0.0817 | 2.3501 |
| C(subreddit)[T.unvaccinated] | 2.1699 | 0.5196 | 1.1516 to 3.1882 | 2.96e-05 | 8.7575 |
| C(subreddit)[T.vaxxhappened] | 0.4016 | 0.2545 | -0.0973 to 0.9004 | 0.1146 | 1.4942 |
| parent_hesitant | 0.505 | 0.3412 | -0.1638 to 1.1738 | 0.1389 | 1.6569 |
| parent_hesitant:C(period)[T.COVID] | -0.1788 | 0.4235 | -1.0089 to 0.6513 | 0.6729 | 0.8363 |
| parent_hesitant:C(period)[T.POST_COVID] | 0.041 | 0.424 | -0.7901 to 0.8721 | 0.923 | 1.0419 |

**S6 Table. Hesitancy rates by period under thresholds matched to each reference, by model.** Crude rates with Wilson 95% confidence intervals and pre- to post-COVID changes, crude and standardized, for confidence, complacency and either dimension.

| Dimension | Model | Threshold matched to | Pre-COVID, % (95% CI) | COVID, % (95% CI) | Post-COVID, % (95% CI) | Change, crude | Change, std. |
|---|---|---|---|---|---|---|---|
| Confidence | Ensemble | Labeled set (main) | 24.3 (22.4–26.4) | 20.3 (18.8–21.8) | 17.5 (16.2–18.9) | −6.8 | −7.1 |
| | | Coder 1 | 25.1 (23.1–27.2) | 20.9 (19.4–22.4) | 17.4 (16.1–18.8) | −7.7 | −7.7 |
| | | Coder 2 | 21.7 (19.9–23.7) | 17.4 (16.0–18.8) | 14.5 (13.3–15.8) | −7.2 | −6.9 |
| | Phi-4-mini-instruct | Labeled set (main) | 22.0 (20.2–24.0) | 17.8 (16.5–19.3) | 16.0 (14.7–17.3) | −6.1 | −6.4 |
| | | Coder 1 | 20.1 (18.3–22.0) | 15.7 (14.4–17.1) | 14.1 (12.9–15.4) | −6.0 | −5.5 |
| | | Coder 2 | 18.4 (16.6–20.3) | 14.1 (12.8–15.4) | 12.8 (11.7–14.0) | −5.6 | −5.2 |
| | Qwen3.5-9B | Labeled set (main) | 23.8 (21.9–25.9) | 20.1 (18.7–21.6) | 17.8 (16.5–19.2) | −6.0 | −7.6 |
| | | Coder 1 | 20.2 (18.4–22.1) | 16.5 (15.1–17.9) | 14.7 (13.5–16.0) | −5.5 | −6.9 |
| | | Coder 2 | 18.1 (16.4–20.0) | 13.8 (12.6–15.2) | 12.4 (11.3–13.6) | −5.7 | −6.6 |
| | Gemma 4 E4B | Labeled set (main) | 21.1 (19.3–23.1) | 19.2 (17.8–20.7) | 17.0 (15.8–18.4) | −4.1 | −6.8 |
| | | Coder 1 | 22.9 (21.0–24.9) | 20.7 (19.2–22.2) | 18.4 (17.0–19.8) | −4.5 | −7.7 |
| | | Coder 2 | 17.8 (16.1–19.7) | 16.0 (14.7–17.4) | 14.0 (12.9–15.3) | −3.8 | −5.8 |
| | gpt-oss-20b | Labeled set (main) | 21.8 (19.9–23.8) | 16.8 (15.5–18.2) | 13.6 (12.5–14.9) | −8.2 | −4.7 |
| | | Coder 1 | 28.3 (26.2–30.4) | 23.7 (22.2–25.3) | 18.7 (17.4–20.1) | −9.5 | −5.2 |
| | | Coder 2 | 24.4 (22.4–26.4) | 20.1 (18.7–21.7) | 15.8 (14.6–17.1) | −8.6 | −4.4 |
| Complacency | Ensemble | Labeled set (main) | 11.3 (9.9–12.9) | 11.5 (10.4–12.7) | 7.9 (7.0–8.9) | −3.4 | −3.5 |
| | | Coder 1 | 8.6 (7.4–10.0) | 8.3 (7.3–9.3) | 5.4 (4.7–6.3) | −3.2 | −3.1 |
| | | Coder 2 | 20.3 (18.4–22.2) | 21.5 (20.1–23.1) | 15.5 (14.3–16.8) | −4.7 | −4.8 |
| | Phi-4-mini-instruct | Labeled set (main) | 9.3 (8.0–10.8) | 8.6 (7.6–9.7) | 6.0 (5.2–6.9) | −3.3 | −1.9 |
| | | Coder 1 | 7.5 (6.3–8.8) | 6.8 (5.9–7.8) | 4.4 (3.7–5.2) | −3.1 | −2.4 |
| | | Coder 2 | 17.8 (16.1–19.7) | 17.9 (16.6–19.4) | 13.0 (11.9–14.3) | −4.8 | −2.5 |
| | Qwen3.5-9B | Labeled set (main) | 10.7 (9.4–12.3) | 10.7 (9.6–11.9) | 8.0 (7.1–9.0) | −2.7 | −2.7 |
| | | Coder 1 | 9.0 (7.8–10.5) | 8.1 (7.1–9.1) | 6.1 (5.3–7.0) | −3.0 | −2.9 |
| | | Coder 2 | 18.8 (17.1–20.7) | 20.5 (19.1–22.0) | 16.2 (15.0–17.5) | −2.6 | −3.2 |

| Dimension | Model | Threshold matched to | Pre-COVID, % (95% CI) | COVID, % (95% CI) | Post-COVID, % (95% CI) | Change, crude | Change, std. |
| --- | --- | --- | --- | --- | --- | --- | --- |
| | Gemma 4 E4B | Labeled set (main) | 10.9 (9.5–12.4) | 11.8 (10.6–13.0) | 9.2 (8.2–10.3) | −1.7 | −2.6 |
| | | Coder 1 | 7.7 (6.5–9.0) | 7.4 (6.5–8.4) | 5.9 (5.1–6.8) | −1.8 | −2.3 |
| | | Coder 2 | 17.6 (15.9–19.5) | 18.6 (17.2–20.1) | 15.8 (14.6–17.1) | −1.8 | −5.0 |
| | gpt-oss-20b | Labeled set (main) | 11.0 (9.6–12.5) | 11.2 (10.1–12.4) | 8.1 (7.1–9.1) | −2.9 | −2.7 |
| | | Coder 1 | 8.5 (7.3–9.9) | 9.0 (8.0–10.1) | 6.2 (5.4–7.1) | −2.3 | −2.4 |
| | | Coder 2 | 20.0 (18.2–21.9) | 19.8 (18.4–21.3) | 13.7 (12.5–14.9) | −6.3 | −4.1 |
| Either | Ensemble | Labeled set (main) | 29.6 (27.5–31.7) | 25.2 (23.6–26.8) | 21.5 (20.1–23.0) | −8.0 | −7.5 |
| | | Coder 1 | 28.9 (26.8–31.0) | 23.8 (22.3–25.4) | 20.2 (18.9–21.7) | −8.6 | −7.7 |
| | | Coder 2 | 32.8 (30.7–35.1) | 29.5 (27.8–31.2) | 24.0 (22.5–25.5) | −8.9 | −8.0 |
| | Phi-4-mini-instruct | Labeled set (main) | 26.0 (24.0–28.1) | 20.2 (18.8–21.8) | 18.5 (17.2–19.9) | −7.5 | −7.1 |
| | | Coder 1 | 23.2 (21.3–25.2) | 17.7 (16.3–19.1) | 15.9 (14.6–17.2) | −7.3 | −6.4 |
| | | Coder 2 | 27.5 (25.5–29.7) | 23.2 (21.7–24.8) | 20.2 (18.9–21.7) | −7.3 | −5.7 |
| | Qwen3.5-9B | Labeled set (main) | 28.7 (26.6–30.8) | 24.8 (23.2–26.4) | 21.7 (20.3–23.2) | −6.9 | −7.2 |
| | | Coder 1 | 24.6 (22.6–26.7) | 20.0 (18.5–21.5) | 17.9 (16.6–19.3) | −6.7 | −7.3 |
| | | Coder 2 | 29.9 (27.8–32.0) | 26.8 (25.2–28.5) | 23.4 (21.9–24.9) | −6.5 | −6.9 |
| | Gemma 4 E4B | Labeled set (main) | 27.7 (25.7–29.9) | 25.3 (23.8–27.0) | 22.3 (20.8–23.8) | −5.5 | −8.5 |
| | | Coder 1 | 27.1 (25.1–29.2) | 23.6 (22.0–25.2) | 21.3 (19.9–22.7) | −5.8 | −8.8 |
| | | Coder 2 | 29.7 (27.6–31.9) | 27.8 (26.1–29.4) | 24.9 (23.4–26.5) | −4.8 | −9.0 |
| | gpt-oss-20b | Labeled set (main) | 27.2 (25.2–29.4) | 21.9 (20.4–23.5) | 18.2 (16.9–19.6) | −9.0 | −5.0 |
| | | Coder 1 | 31.8 (29.7–34.0) | 26.4 (24.8–28.1) | 21.7 (20.3–23.2) | −10.1 | −5.8 |
| | | Coder 2 | 34.1 (31.9–36.4) | 30.1 (28.4–31.8) | 23.2 (21.7–24.7) | −11.0 | −6.2 |

Labeled set (main): main analysis, thresholds set so each model’s hesitancy rate on the labeled set equals the first author’s (SJ) rate on that set. Coder 1 and Coder 2: thresholds set so each model’s hesitancy rate on the 100-entry test set equals that coder’s rate. Ensemble: hesitant if at least 2 of 4 models. Change: post-COVID minus pre-COVID, percentage points; std. = standardized to the pre-COVID subreddit mix. Labeled entries keep their human labels.

**S1 Fig. Confidence-specific analyses. A: crude and standardized period rates. B: community type by period. C: three-month rolling monthly rate and monthly vaccine-focused share.**

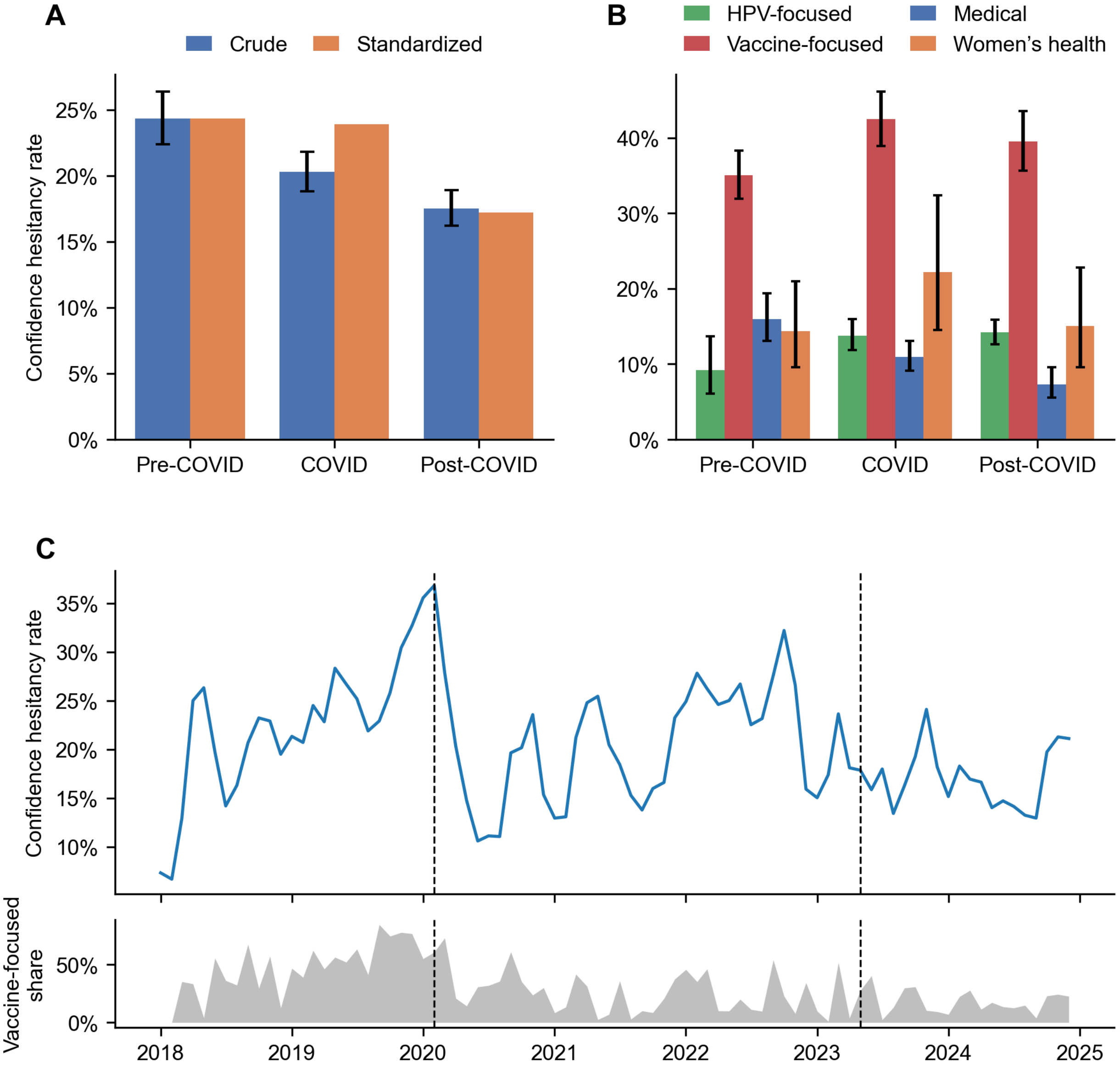

**S2 Fig. Complacency-specific analyses. A: crude and standardized period rates. B: community type by period. C: three-month rolling monthly rate and monthly vaccine-focused share.**

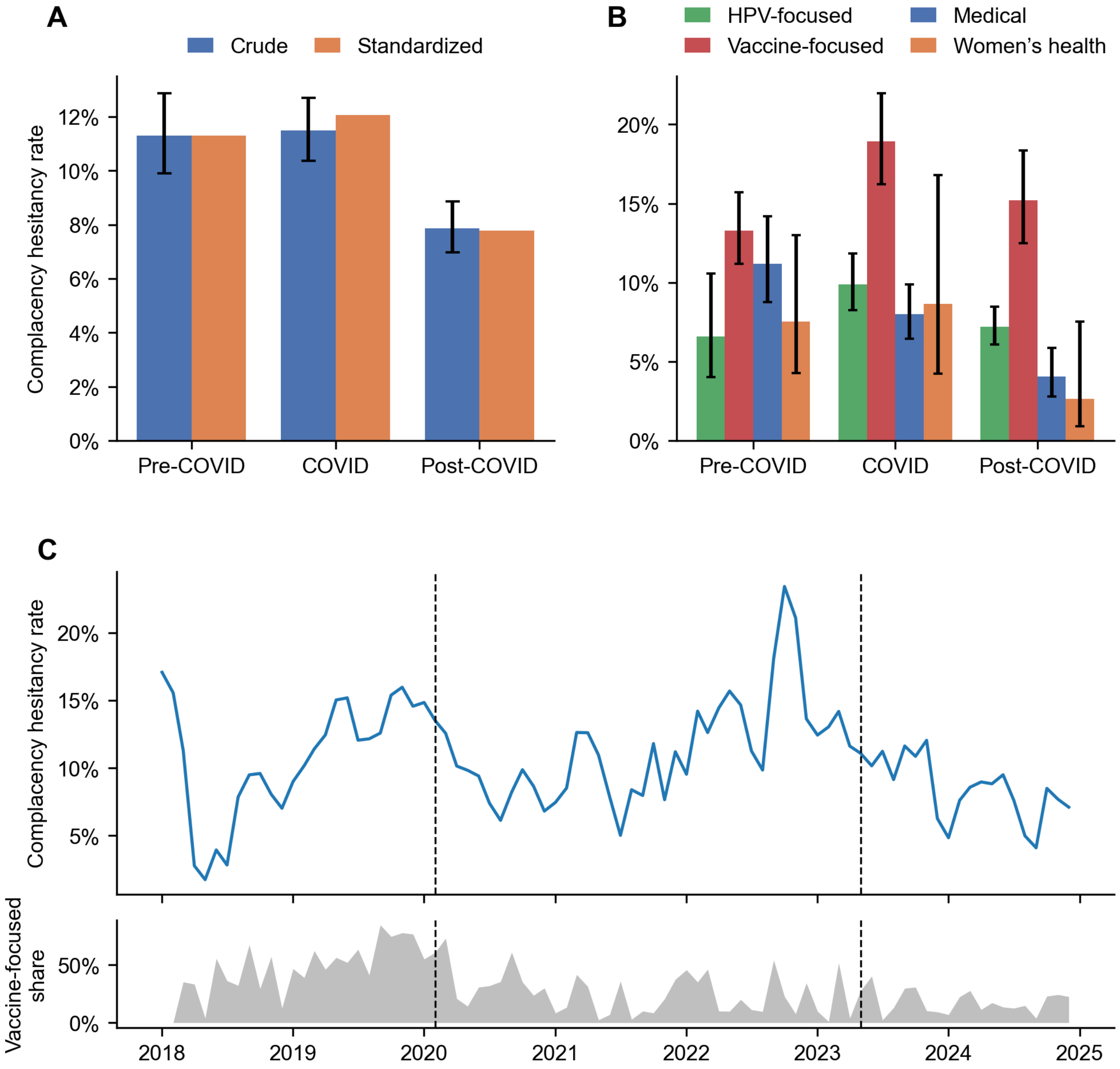

**S1 Checklist. STROBE checklist for cross-sectional studies.**

**S2 Checklist. TRIPOD-LLM checklist.**